%% file: anticipating_epilepsy.tex
\documentclass[onefignum,onetabnum,dvipsnames]{siamonline250211}

\usepackage{lipsum, xcolor}
\usepackage{amsfonts, amsmath}
\usepackage{graphicx}
\usepackage[most]{tcolorbox}
\usepackage{python}
\usepackage{booktabs}
\usepackage{pdflscape}
\usepackage{epstopdf}
\usepackage{algorithmic}
\usepackage{tikz}

\usepackage{booktabs}
\usepackage[table]{xcolor}
\definecolor{stripe}{gray}{0.94}
\definecolor{head}{RGB}{38,70,110}

\usetikzlibrary{shapes,arrows,calc}

\ifpdf
  \DeclareGraphicsExtensions{.eps,.pdf,.png,.jpg}
\else
  \DeclareGraphicsExtensions{.eps}
\fi

\usepackage{enumitem}
\setlist[enumerate]{leftmargin=.5in}
\setlist[itemize]{leftmargin=.5in}

\newsiamremark{remark}{Remark}
\newsiamremark{hypothesis}{Hypothesis}
\crefname{hypothesis}{Hypothesis}{Hypotheses}
\newsiamthm{claim}{Claim}

\headers{On early warning for epileptic seizures}{Mazen Alamir}
\title{On early warning for epileptic seizures via patient-specific  parsimonious  implicit piece-wise polynomial normality characterization of single EEG channels}

\author{Mazen Alamir\thanks{Univ. Grenoble Alpes, CNRS, Grenoble INP, GIPSA-lab, 38000 Grenoble, France
  (\email{mazen.alamir@cnrs.fr}, \url{https://www.mazenalamir.fr}).}}

\usepackage{amsopn}

\newcommand{\e}{\ \\ \ \\}

\makeatletter
\newcommand*{\addFileDependency}[1]{
  \typeout{(#1)}
  \@addtofilelist{#1}
  \IfFileExists{#1}{}{\typeout{No file #1.}}
}
\makeatother

\newcommand*{\myexternaldocument}[1]{%
    \externaldocument{#1}%
    \addFileDependency{#1.tex}%
    \addFileDependency{#1.aux}%
}

\ifpdf
\hypersetup{
  pdftitle={Early detection of epileptic seizures},
  pdfauthor={Mazen Alamir}
}
\fi

\myexternaldocument{ex_supplement}

\begin{document}

\maketitle

\begin{abstract}
  In this paper, it is shown that EEG signals obey dynamical relationships that show a universal structure among the patients. Such dynamical relationships are defined for each EEG channel and hence express something different from synchronization or complexity. The parsimonious identification of the parameters of this structure for each channel and on a patient-specific basis enables to characterize the interictal state. Drifts from this state, as witnessed by the residuals of the relationships might precede, by a decent amount of time (median of 26 min), the seizure onset enabling an early warning to be set, at least for a subset of patients. This enables early warning to be designed using a single (or very few) channel. This  might facilitate the emergence of EEG-based discreet wearable devices serving as personalized warning tool. An appealing feature of the proposed solution lies in the fact that personalized initial setting of the algorithm can be computed based only on the patient-related short recordings during a single interictal period. This paper relates the recent investigation following this path in which a widely used publicly available dataset (\texttt{CHB-MIT}) of annotated recordings are used to serve as a preliminary proof-of-concept. In addition to the residual design, a new validation and selection methodology is proposed following a thorough discussion of the drawbacks of the currently used metrics. 
\end{abstract}

\begin{keywords}
  Epileptic seizures, Early warning, Normality Characterization, Parsimonious Identification, Implicit Piece-wise Polynomials, \texttt{CHB-MIT} Dataset, Sensors Eligibility. 
\end{keywords}

\begin{AMS}
  26A24
\end{AMS}

\tableofcontents

\section{Introduction}
\begin{figure}
    \centering
    \includegraphics[width=0.6\linewidth]{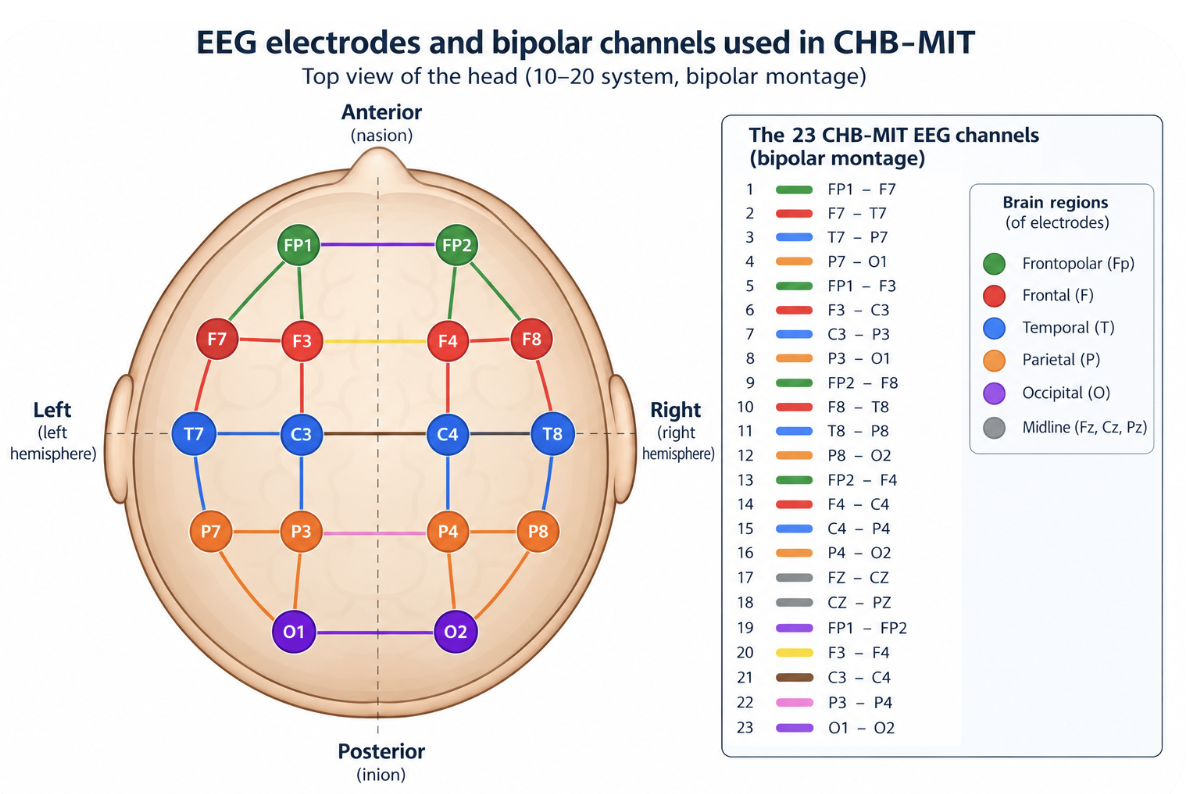}
    \caption{\noindent The position of the EEG channels included in the datasets CHB-MIT \cite{Guttag2010CHBMIT} used in the current paper. }
    \label{fig:CHB-MITcrane}
\end{figure}

The ability to trigger early warning of epileptic seizures is a major topic for patients with medically intractable epilepsy because of obvious practical and safety-related reasons. The main dedicated literature considers that such a task might be achieved by algorithms that use electroencephalogram (\textbf{EEG}) signals as inputs (see Figure \ref{fig:CHB-MITcrane}). The possibility to deliver early warnings based on EEG signals requires the implicit assumption that, prior to a seizure's onset, some consistent differences appear in the behaviour of these signals, during some non vanishing time intervals (also called leading time) preceding the seizure's onset (\textit{preictal} periods)  compared to their behaviour during the \textit{interictal} periods\footnote{These are defined to be sufficiently far from the seizure so as to be representative of the \textit{normal} state.}. This assumption is likely to hold for focal epilepsies \cite{dasilva2003}.
\e 
Unlike the topic of seizure's onset detection \cite{shoeb2010, gardner2006} which is both easier to achieve and for which the training and testing dataset preparation and labelling is quite straightforward, the early detection paradigm is much trickier to define and the task is much harder to achieve. Nevertheless, early detection is definitively more important to address than seizure onset's detection as it enables preventive actions to be undertaken. 
\e The topic of designing early warnings of epileptic seizures encompasses two major independent questions: \\
\begin{enumerate}
    \item The first question concerns the indicator, also called \textbf{residual},  to use and its associated \textbf{threshold}. A residual is generally a computed indicator that is below the threshold far from the seizure's onset while it goes beyond its threshold in a leading time before a seizure. The residual might be computed using an aggregated number involving the measured signals from all the EEG channels, from a single channel or from a strict subset of the available EEG signals. A brief overview of existing residual generators in the literature is provided in Section \ref{sec:state-residuals}. \\
    \item Regardless of the way the alarm trigger is designed, the second crucial question concerns the \textbf{performance metrics} that should be used in order to assess the relevance of the resulting early warning system \cite{andrzejak2009}. It seems that as far as a binary decision is considered, for an alarm that precedes a seizure by a time ranging from few seconds to two hours, choosing whether this alarm should be considered as an \textit{early warning}, \textit{missed detection} or a \textit{false alarm} appears, in many contributions, to be a question of convention that results from a set of arbitrary settings. The level of confusion in the characterization of alarms that precede a seizure justifies some quite recent papers attempting to answer the question of whether such algorithms are \textit{better than chance}.  This issue is also in Section \ref{sec:state-metrics}
\end{enumerate}
\subsection{Paper's contributions}
The present contribution proposes some novelties addressing both questions. More precisely: \\ 
\begin{itemize}
\item  A residual generation methodology is proposed which is based on the characterization of interictal normality per channel. This characterization is based only on healthy time series (one class method) without the need of previously recordings involving seizures onsets. It is obtained by  exhibiting \textbf{parsimonious} implicit piece-wise relationships that link successive measurements of each single channel. The algorithms involved in the interictal normality characterization have been recently developed and successfully applied to characterize the normality in various applications such as anomaly detection in robotics \cite{alamir-staubli-2025}, event detection through physiological sensors during operation under anaesthesia \cite{alamir:hal-05520250} as well as in context-dependent parametric anomaly detection benchmark \cite{alamir:hal-05533907}. The parsimonious character of these relationships offers an a priori better generalization power (hence reducing the risk of false alarm) and  enables a robust characterization using generally less amount of data. The results of the present paper add a new assessment to these nice properties. \\
\item A new assessment methodology is proposed that avoids the difficulty of characterizing the alarm prior to seizures onset. This is done by exploiting the fact that the \texttt{CHB-MIT} seizures' dataset \cite{guttag2010} used in the current work contains, for each patient, many quite long files for which the status of the measurements is clearly interictal. The idea is then to characterize the false alarm rate of a residual generator (with its threshold) using only these \textit{healthy} time series (on a train/validation file-based split basis) and to consider each detection prior to seizure in the other datasets to be an early warning for which the statistics are then provided for each patient. Moreover, only those channels that \textit{pass} the so-called stability test on the validation seizure-free time series are used to design early warning systems. This approach addresses many drawbacks of current evaluation methods that are also discussed in detail with its underlying conjectures. \\
\end{itemize}
The paper is organized as follows: First an analysis of the existing literature on both questions discussed above is provided in Section \ref{sec:state} together with a detailed discussion of some of the drawbacks of the commonly used metrics. The dataset \texttt{CHB-MIT} used in the paper is briefly described in Section \ref{sec:dataaset} as this facilitates the description of the methodology. Section \ref{sec:residual_gen} describes the proposed per-channel residual generator. Section \ref{sec:evaluation} shows the evaluation of the resulting early warning system on the \texttt{CHB-MIT} dataset \cite{guttag2010} which is first described together with the evaluation procedure and a detailed discussion of the results. The paper ends with Section \ref{sec:evaluation} that summarizes the paper findings and gives some hints for further investigation. 

\section{Brief sketch of the literature}\label{sec:state}

\subsection{Methods for residuals generation}\label{sec:state-residuals}
In this section a rapid survey of the state of the art regarding residual generation is proposed in order to clearly position the contribution of the present paper. Given the quite wide literature on the topic, only representative works are mentioned for each category. Moreover, as discussed above, only the works related to the early warning problem are considered excluding those targeting the seizure detection problem. 
\subsubsection{Early works: nonlinear analysis of EEG time-series}\label{sec:earlyworks}
The principle of EEG behaviour's change prior to a seizure onset has been confirmed in the early work \cite{lehnertz1998} which showed evidences of an increase in the synchrony between pathologically discharging neurons. This increase induces a drop in some nonlinear indicators of complexity in the preictal period (few minutes of leading times have been reported on some patients). Similar findings associated to similarity measures have been reported in \cite{levanquyen2001} leading to a potential of $7$-min early warning. In \cite{iasemidis2003}, it was shown that an  increase of the short-term Lyapunov exponent which is an indicator of stability for a single channel's signal can be observed prior to seizure's onset. The analysis showed leading times up to 70 min. 
\e 
At the time of the above mentioned works however, the evaluation metrics and their underlying best practices were not yet fully established as they are today with the \textit{emergence} of Machine Learning (ML) and Data Science (DS) related literature. Rather, the observations have been made on some specific patients' recordings establishing a sort of proof-of-concept that is supported by visual examination of the used indicators. In particular, no thresholds were computed nor statistics on false alarm and detection rate over extended test-dedicated datasets. For more examples of such nonlinear characterization of time series, see \cite{mormann2007}.
\e The lack of systematic evaluation prevents general assessment of the stated performances. Nevertheless, these early works provided orders of magnitude of possible early warning instances which served as a strong motivation for the next generation of ML-based approaches that emerged few years later. 
\subsubsection{Supervised classical ML approaches}
Machine Learning approaches are generally based on the use of binary classifier-like models that use windows of sensors' time series as input and provide an output that makes prediction inside the set $\{\texttt{preictal}, \texttt{interictal}\}$. This has an immediate implication regarding the learning dataset: the need for a quite large number of labelled instances of both classes. Since such a condition is difficult to meet for each single patient, recordings from a set of patients is generally used in training the models. Different structures (SVM with different kernels, Logistic Regression, MLP, etc.) can be used with different settings for each of them as well as different combination of channels leading to rich combinatoric of alternatives. A posteriori examination of the best pairs of (alternative, patient) can be performed leading, in some papers, to the so called best results per patient. It is however mandatory to keep in mind that all alternatives are trained using mixed recording from different patients. Under the assumption of patient-specific deviation from normality, this fact might be in principle a source of highly sub-optimal characterization. Some representative instances of such works are discussed below. 
\e 
One of the rare dataset where truly patient-specific models might be obtained is reported in \cite{cook2013} where data is collected during several months for each of the few patients involved in the project in order to allow for a truly patient specific supervised classification to be performed. Not surprisingly though, the model provides probabilities rather than binary prediction. 
\e 
The work in \cite{bandarabadi2015} uses all the EEG channels in order to build features that are based on relative values of spectral indicators. Based on such features, a Gaussian Support Vector Machine (SVM) structure is trained via supervised two-classes learning based on annotating time-series as \textit{preictal} or \textit{non preictal}. Different annotations were involved  depending on the presumed maximum duration of the preictal period (10, 20, 30 and 40 min are used). These rather arbitrarily and generically erroneous choices obviously lead to different performance scores. The best reported performance (among different possible combination of indicators) achieved 75.8\% of detection rate (87 seizures onsets were involved) for a false alarm rate of 0.1h$^{-1}$. Statistics involve 24 patients. Here the 75.8\% is the best among the different ways of selecting features. Moreover, the effectively selected features are different for each patient, the best is used based on the a posteriori test dataset. This makes the reported results appear rather as a possible proof of concept than a performance assessment. 
\e The same limitation applies to the work reported in \cite{mirowski2009} where signals from all the channels are used to derive bivariate features of EEG synchronization (cross-correlation, nonlinear inter-dependence, wavelet synchrony, etc.). The resulting features were used to train different kinds of structures (SVM, Logistic Regression and Convolutional Neural Networks) with different settings for each leading to 21 different models. The training is performed using two-classes supervised classification paradigm. Here again, performance results are defined using all of the 15 patients data. Best results yield a 71\% sensitivity for 0 false alarm on the  Freiburg dataset\footnote{https://epilepsy.uni-freiburg.de/freiburg-seizure-prediction-project/eeg-database}. These best results are based on the best of 18 combinations of features that is a posteriori chosen per patient. The main limitation of this scheme is stated by the authors themselves as follows: \textit{The main limitation of our patient specific multiple-method approach lies in the lack of a criterion for choosing the best combination of methods for each patient, other than cross-validating each method on long EEG recordings \cite{mirowski2009}.} It is interesting to underline though that an average leading time of almost 60 min is reported among the best results. 
\e A similar SVM-based approach using the same Freiburg dataset \cite{Klatt2012} is proposed in \cite{park2011} where multiple channels are involved in the design of multivariate features\footnote{As a matter of fact these are obtained by concatenating the features for a set of single channels.} that are taken to be the power spectrum in a specific frequency band. Although these per channel features might have been used on single channels residual generator basis, multiple channels have been used for better performance. Unfortunately the reported results correspond to rather high and unacceptable level or false positive (0.27h$^{-1}$) despite of the removal of isolated false alarms. Comprehensively, the corresponding  detection rates went beyond $94\%$. No other operational pairs of values were provided. 
\subsection{Supervised, deep learning-based approaches} These approaches share the same characteristic described in the ML-related section, namely: the binary classification paradigm. As mentioned above, this implies the need for training on large datasets corresponding to different patients. Moreover, all of these works fuse all channels in one input tensor and never use a per-channel characterization of normality. 
\e 
The different related approaches mainly differ by the mathematical structure of the Deep Neural Network (DNN) that defines the model and the way the statistics are derived. The model might be Convolutional Neural Network (CNN) \cite{truong2018,khan2018}, Long Short-Term Memory (LSTM) \cite{tsiouris2018}, Bi-directional LSTM (Bi-LSTM) operating on features generated via an Auto-Encoder \cite{daoud2019}. Interestingly enough, the last reference \cite{daoud2019} considers the training per patient through a Leave-One-Out (LOO) principle. The leave-one-out approach applies to the set of seizures while the set of used patients witnessed a number of seizures ranging from 3 to 7. This is difficult to accommodate with a claimed detection rate of 99.72\% (for a false alarm rate of 0.004). Moreover, the way the seizure-free intervals used in the different LOO trials are chosen is not precisely described. In general, very high scores such as the one claimed in \cite{tsiouris2018, daoud2019} wrongly result from segment-level split combined with short horizons leading to sorts of \textit{data leakage}. The more realistic chronological, seizure-wise splits give lower figures \cite{truong2018, kiralkornek2018}.
\subsection{One class learning: No seizure involved in the normality characterization}\label{sec:noseizure}
The work reported in \cite{mormann2005} followed a different path that does not use preictal instances in the learning. Rather 30 univariate (statistical moments, variance, skewness, kurtosis, etc.) and bivariate (cross correlations, phase synchrony, mean phase coherence, etc.) measures  are computed from each single channel and used with associated thresholds computed from seizure-free segments. ROC-plots are used as a performance indicator over 18 patients. Results shows better performance for bivariate features. Examination of the best ROC curve shows a sensitivity of 80\% for a specificity of 20\%. The work in \cite{iasemidis2003} already cited in Section \ref{sec:earlyworks} and involving the use of short term Lyapunov exponent belongs to this category.
\e 
\begin{center}
\tikz{
\node[rounded corners, fill=MidnightBlue!5, inner sep=6mm](Y){
\begin{minipage}{0.8\textwidth}
\color{MidnightBlue} Anticipating the following sequel, this contribution falls in this category as the proposed residual is based on the identification of invariant implicit autoregressive relationships \textbf{(per channel and per patient)} that hold during interictal periods and can therefore be identified using only seizure-free datasets. 
\end{minipage}
};
\node[above] at(Y.north){\textbf{\sc This paper's residual generation principle}};
}
\end{center}
\subsection{Discussion regarding the residual's design}
From the above brief presentation of the existing methods in the literature, it comes out that, except for very few early works cited in Sections \ref{sec:earlyworks} and \ref{sec:noseizure}, the majority of works share use the paradigm of \textbf{binary classification} between preictal and interictal measurements. This needs labelled dataset containing both classes.
\e 
There are some drawbacks that are inherently induced by this choice . First of all, the binary classification needs the two classes to be represented by instances in the dataset. while this is quite easy for interictal periods\footnote{By taking these periods quite far from any seizure.}, it is much more tricky for the preictal periods that might be very different between patients and even between seizures of the same patient. Taking very short periods before the seizure (so as to be sure of the preictal character) might lead to short early detections while taking too large periods lead to interictal periods\footnote{In terms of the absence of difference in the sensors output compared to interictal periods.} being labelled as preictal and hence reduces the quality of the training data. 
\e In addition to this labelling issue, there is a fundamental dilemma in terms of the definition of the training data. Indeed, there are two options: either a set of recordings from a cohort of patients are used to build a single training dataset in which case the difference between patients is ignored leading to a low precision model; or a different model for each patient is built using her own recordings which generally lead to either highly unbalanced dataset (few seizures are present) or to too small datasets for training (when taking a comparable number interictal periods to the number of seizures). 
\subsection{Performance metrics}\label{sec:state-metrics} As far as binary predictors are concerned, there are mainly two performance metrics in the literature: \\
\begin{figure}
    \centering
    \includegraphics[width=0.9\linewidth]{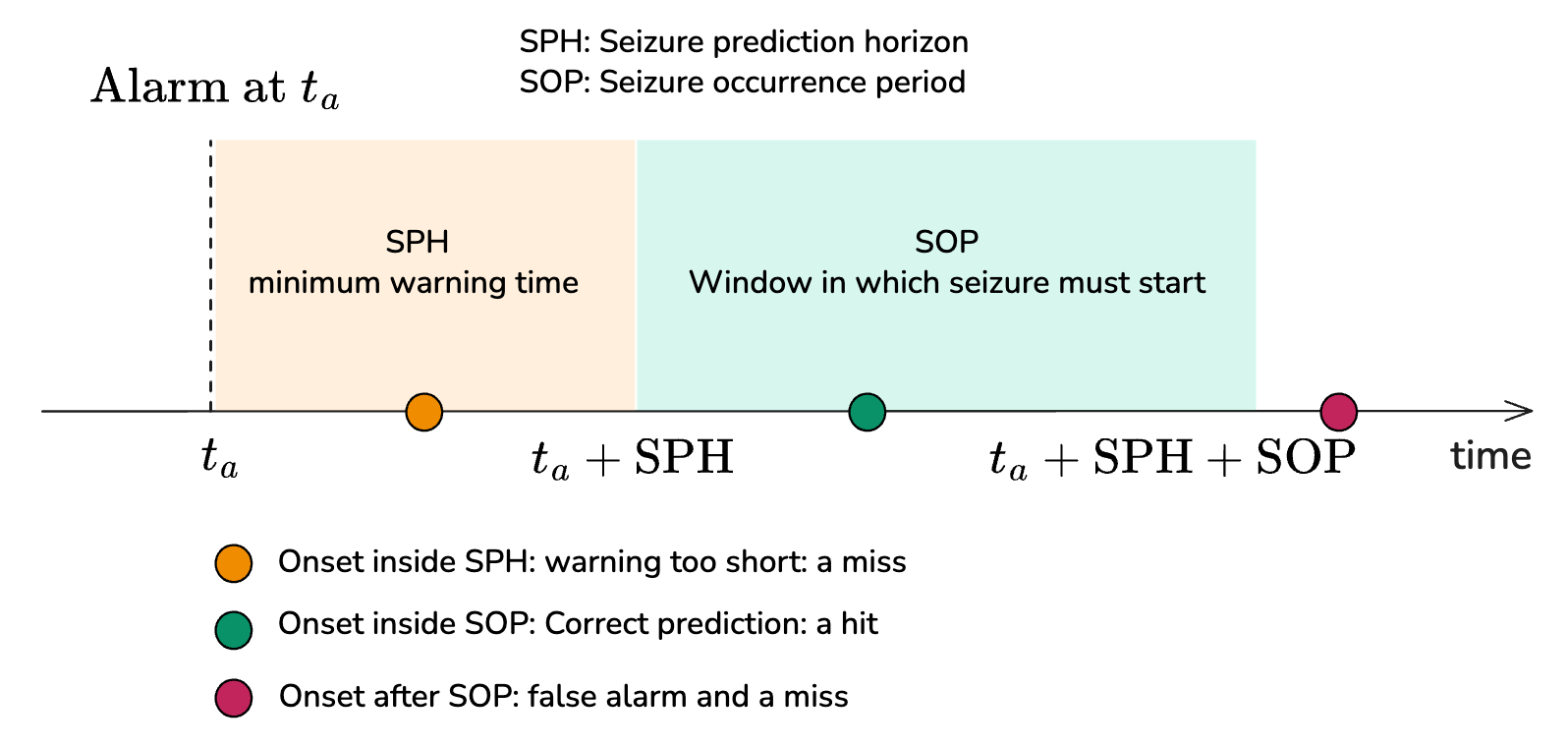}
    \caption{The \text{\sl \textbf{SPH/SPO}} event-based evaluation metric \cite{winterhalder2003}. An alarm raised at instant $t_a$ is a correct prediction only if the seizure occurs inside the SOP interval. If the seizure's onset arrives before the beginning of the SOP interval, a missing detection is considered while a false alarm is declared if the seizure's onset occurs after the end the SOP interval.}
    \label{fig:SPH-SOP}
\end{figure}
\subsubsection{Event-based performance definition: the SOP/SPH framework}\label{sec:eventbased}
This framework has been proposed in \cite{winterhalder2003} (Figure \ref{fig:SPH-SOP}) and since it was widely used in the literature \cite{bandarabadi2015, truong2018, truong2019gan, khan2018, park2011, cook2013}. In this framework, two numbers are a priori defined which are (see Figure \ref{fig:SPH-SOP}): the Seizure Prediction Horizon (\textbf{SPH}) and the Seizure Occurrence Period (\textbf{SOP}). Once these numbers are chosen, for a given alarm that is raised at instant $t_a$, the following possibilities are considered (see Figure \ref{fig:SPH-SOP}):\\ 
    \begin{itemize}
        \item a seizure occurring inside $[t_a+\text{SPH}]$ is considered to be missed (failure in detection or false negative).\\
        \item a seizure occurring inside $[t_a+\text{SPH}, t_a+\text{SPH+SOP}]$ is considered to be detected (true positive) \\
        \item a seizure occurring beyond $t_a+\text{SPH+SOP}$ triggers a false alarm (false positive)\\
    \end{itemize}
    Obviously, as all these events are defined for a specific choice of the pair (SPH, SOP), this framework is only useful if a dashboard of performance indicators is provided for a matrix of possible choices of this pair. For instance, one can imagine a fixed acceptable rate of false positive for which all possible values of the detection rate is examined via different choices of the pair (SPH, SOP). Unfortunately, despite the large number of contributions using this evaluation framework, such parametrized evaluation is rarely reported in the literature making the performances difficult to compare among contributions. 
    \e Notice also that the framework provides no distinction between all early detections that lie inside the SOP interval while these might correspond to quite different leading times. On the contrary, a chosen SPH set a minimum value of the leading time for all detected seizures. 
    \e 
    It is difficult to ignore the quite arbitrary character of this framework. To show this, assume that one set SPH+SOP to 1h and that the seizure onset comes 65 minutes after $t_a$. This would obviously be a good alarm for anybody and it will nevertheless be considered as a False alarm. Similarly, assuming that SPH is set to 10 min and the seizure onset comes 8 min after $t_a$. These 8 min might still be valuable for a patients and it will nevertheless be considered as a missing detection. Now assuming that a whole dashboard is produced for different values of the pair (SPH, SOP), the way to use this dashboard in real life is still not clear. Moreover, if scuh a dashboard is established for each patient individually (and this should obviously be the case), the robustness of its probabilistic content would be weak and will certainly changes significantly as new seizures arrive.

\subsubsection{Segment-based classification metrics}
In this framework, the recordings are decomposed into windows of predefined length and labelled as preictal or not according to the original labelled regions to which they belong \cite{mormann2005,mirowski2009,brinkmann2016,tsiouris2018,kuhlmann2018,daoud2019,dissanayake2021}. Once this is done, a standard binary classification scores are used as performance indicators. 
\e Notice however that, as in any ML problem, the results drastically depend on whether the train/test split of the set of windows is done randomly or chronologically. Indeed random split leads to data leakage because of the presence of neighbouring windows for the same seizure in both train and test datasets. This is what wrongly leads to sensitivities over $99\%$  and an almost zero false positive rates \cite{tsiouris2018,daoud2019}. Chronological split builds test datasets that includes seizures that came after all those used in the training set so that no same seizure-related leakage occurs in the evaluation. More radically, a patient-based split is used in the evaluation by \cite{dissanayake2021} which is made possible because a shared model among all patients is designed\footnote{A design that shows other major drawbacks given the variability among patients.}. 
\e While this performance evaluation method avoids the drawbacks associated to the previous event-based method (Section \ref{sec:eventbased}) in terms of the arbitrary choice of the pair (SPH, SOP), it shows different drawbacks. Indeed, the relevance of the resulting performance metrics depend on the quality of the original labelling of the preictal periods which is, as already mentioned, very difficult to appreciate for each patient and each seizure. An imperfect original labelling of preictal periods finds its way to the final performance scores. 
\subsubsection{Discussion about the relevance of aggregating statistics over patients}\label{dicussionAggStats}
Regardless of the class of evaluation metrics (event-based or segment-based) being used, the final statistics are generally aggregated over all patients from those computed for each single patient. The conjecture underlying the current contribution is that this aggregation might induce misleading conclusions regarding the evaluated solutions. 
\e This claim is based on the following two conjectures: \\
\begin{enumerate}
    \item The very possibility to characterize the normality of time series far from the seizures' onset using few \textit{interictal samples},  differs among patients. In other words, some patients time series show greater variability. For those patients, it might be impossible to reach an acceptable false alarm rate that still allows for a decent early detection rate. To say it differently, there might be patients for which the variability inside the seizure free segments is of the same order of magnitude than the variability between interictal and preictal segments. Such patients' statistics steer down the aggregated performance indicators. \\
    \item Among those patients for which the normality can be tightly characterized using few seizure-free samples, there is a subset of patients for which no signs of forthcoming seizures materialize in the EEG signals. This leads to low early detection rate and hence to statistics that steer the aggregated statistics below. \\
\end{enumerate}
The fact is that aggregating the statistics among all patients is relevant only if one agrees with the following statement: \vskip 2mm
\begin{center}
\textbf{Statement 1.}  \textit{\color{MidnightBlue} A solution is relevant only if it shows benefit to all patients.}
\end{center}
\vskip 1mm But adopting this statement contradicts everyday medical practices regarding many diseases. All treatments/devices are not effective on all patients. This might be also the case of seizures early warning oriented solutions. They might be effective and hence used for only a subset of candidate patients. The two preceding examples of patients (high variance in normal time series and/or non observability over segments preceding the onsets) characterize those patients for which such devices would be impossible to configure. 
\e This being said, the solution cannot be to equip all patients with the device and hope that it might work. Rather, a precise protocol should be set in order to figure out whether it is worth to attempt a successful configuration on a specific patient. Under this condition, one can adopt the following alternative statement: 
 \vskip 3mm
\begin{center}
\begin{minipage}{0.8\textwidth}
\textbf{Statement 2.}  \textit{\color{MidnightBlue} A solution is relevant if it can provide better live for a subset of eligible patients with the  eligibility being established through explainable conjectures and a simple checking  process.}\label{stat2}
\end{minipage}
\end{center}
\e  
The whole framework developed in the remainder of this contribution is inspired by the last statement. More precisely, Section \ref{sec:dataaset}  describes the dataset used in the study is first described so as to be referred to when illustrating the different concepts and definitions involved in the methodology. The residual generation method is then described in section \ref{sec:residual_gen} and its results on the 20 first patients of the dataset \texttt{CHB-MIT} are shown in Section \ref{sec:evaluation} which starts by precisely defining the evaluation process and metrics. Finally, Section \ref{sec:conc} summarizes the paper's finding and gives some hints for further investigation. 
\section{Brief description of the \texttt{CHB-MIT} dataset}\label{sec:dataaset}
\begin{figure}
    \centering
    \framebox{\includegraphics[width=0.95\linewidth]{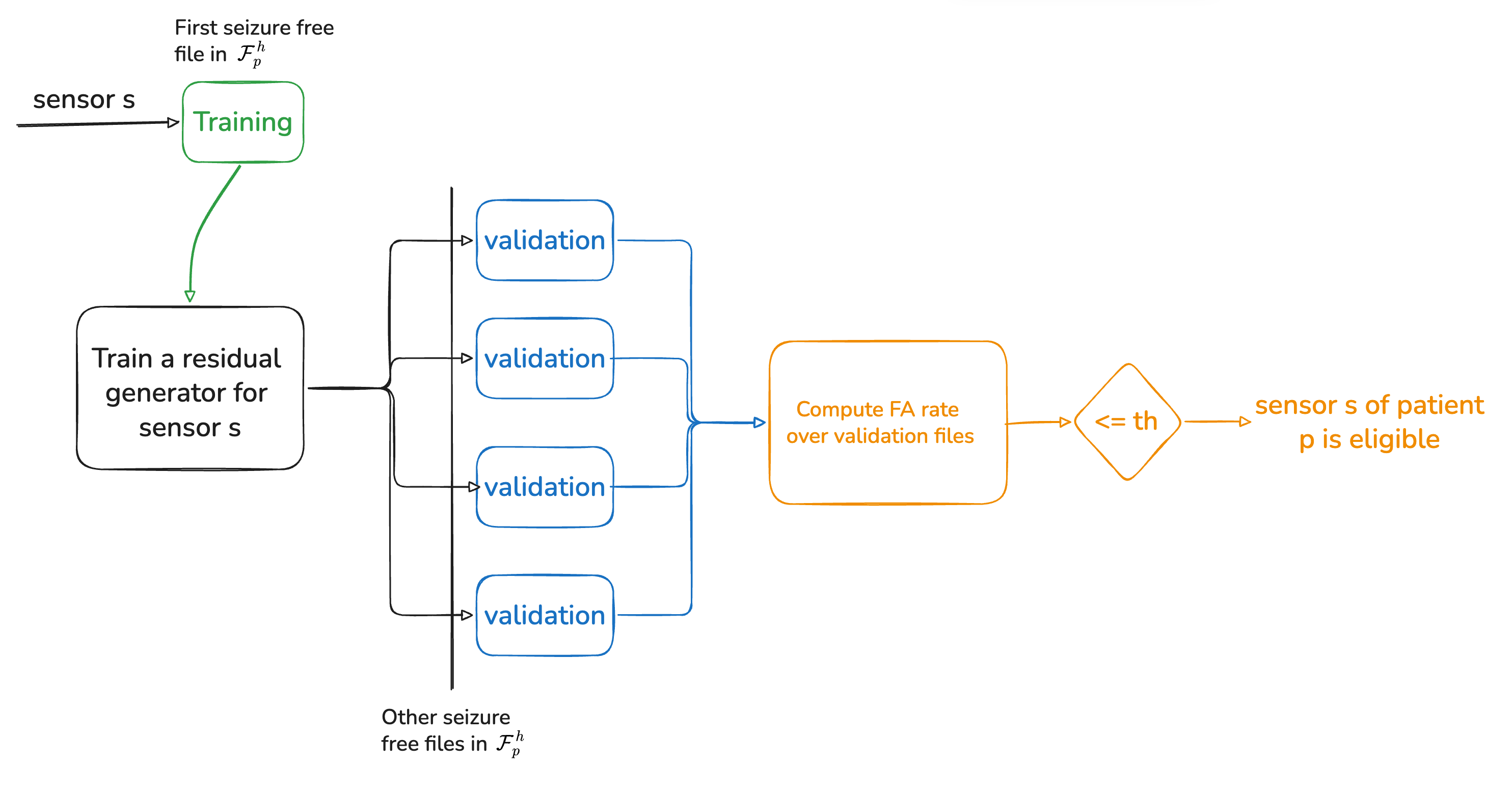}}
    \caption{\noindent Sketch of the eligibility determination for sensor $s$ of patient $p$. One single healthy file in $\mathcal F_p^h$ is used to design interictal normality characterization-related residual generator. The sensor is declared as \textit{eligible} if the false alarm rate over all the four unseen healthy validation files in $\mathcal F_p^h$ is lower than the threshold \texttt{th} (\texttt{th}=0.01\% is used hereafter).}
    \label{fig:eligibility}
\end{figure}

\begin{figure}
    \centering
    \includegraphics[width=\linewidth]{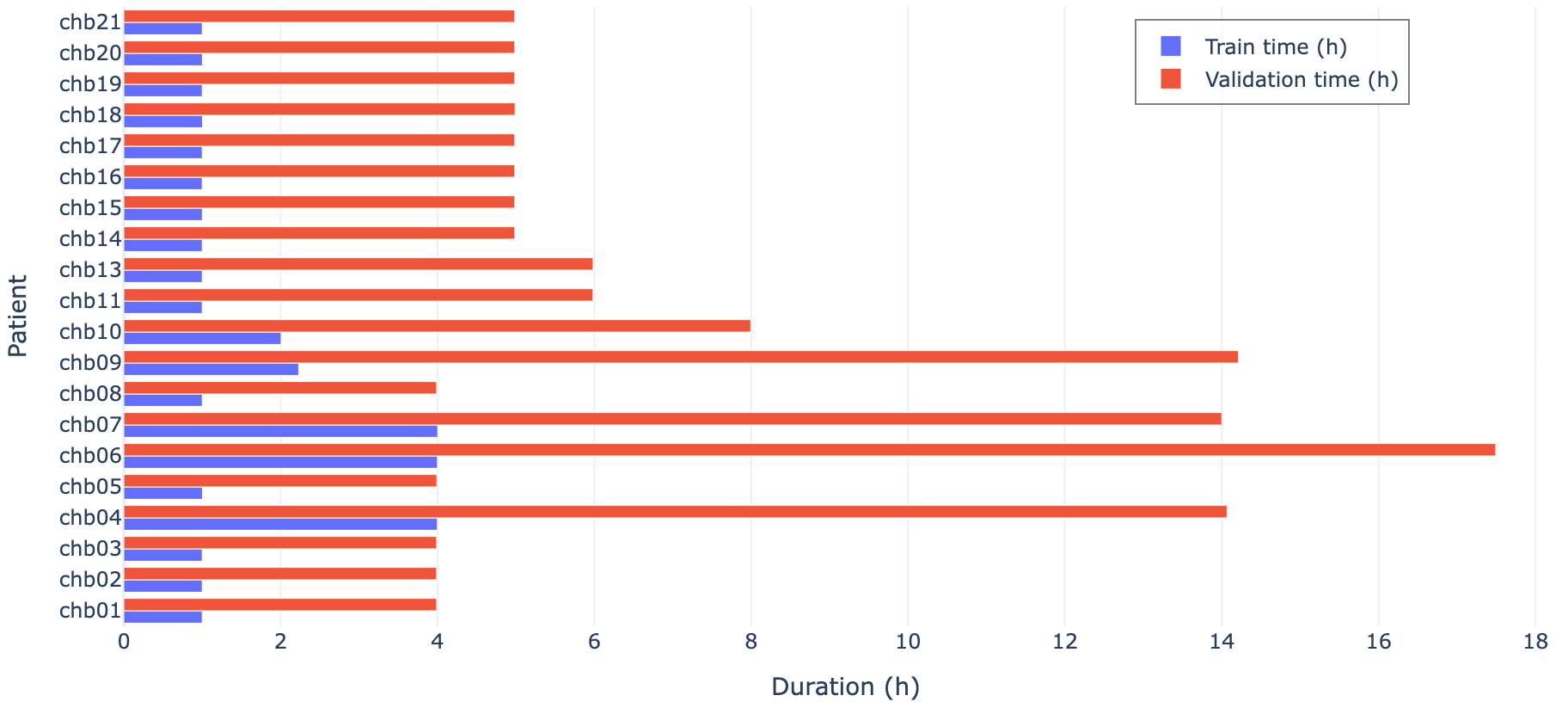}
    \caption{\noindent Durations (in hours) of the seizure-free training files and the cumulative duration (in hours) of the seizure-free validation files for all the patients used in the study.}
    \label{fig:train_stats}
\end{figure}

This section provides a short description of the dataset \texttt{CHB-MIT} used in the present contribution. It also gives some notation and preprocessing details that are proper to this contribution in order to derive the evaluation metrics. 
\e 
The CHB-MIT Scalp EEG Database is a publicly available dataset developed jointly by Boston Children’s Hospital and the Massachusetts Institute of Technology (MIT) \cite{shoeb2009,guttag2010}. It contains long-term scalp electroencephalogram (EEG) recordings from pediatric patients suffering from drug-resistant epilepsy. The dataset comprises 24 recording cases, including 23 cases corresponding to 22 subjects in the original collection. EEG signals were acquired at a sampling frequency of 256 Hz with 16-bit resolution, typically using 23 channels arranged according to the international 10–20 electrode placement system. The recordings are provided in European Data Format (EDF) and contain 198 annotated epileptic seizures, with precise onset and offset times. The dataset is widely used for developing and evaluating machine-learning algorithms for epileptic seizures' detection and prediction.
\e 
In this study the following set of \textbf{20 patients} is used\footnote{The downloaded data for patient \texttt{chb12} are declared to be corrupted.}: 
\begin{equation}
\mathbb P := \Bigl\{\texttt{chbxx}\Bigr\}_{\texttt{xx}\in \{01, 02, \dots, 11, 13, \dots, 21\}}
\label{setofpatients}
\end{equation}
\e 
For each patient in the dataset, two sort of files are available: \\ 
\begin{itemize}
\item Files with no seizures for which EEG recordings are supposed to be recorded quite far from any seizure onset. As such, they can be legitimately used to train a model for interictal normality. This set of files, for a patient $p$, is denoted shortly hereafter by $\mathcal F_p^h$, namely:
$$\mathcal F_p^h\quad \text{denotes the set of interictal recoding files for patient $p$.}$$
\item Files where at least one seizure onset is present in the recordings. The data describing the start and end times of these seizures for each patient $p$ is described in a file named \texttt{chbxx-summary.txt} where \texttt{xx} is the patient number as defined in \eqref{setofpatients}. This file contains the starting and the ending times denoted respectively by $t_0$ and $t_1$ for each seizure onset. Depending on the files, one or multiple onset occurrences might be present in the same file. When more than one seizure onset is present in the same file, the scheme depicted in Figure \ref{fig:couperfile} is used, in this contribition, in order to divide the single file containing $n$ onsets into $n$ individual files containing each, one single seizure onset. 
\e 
The set of resulting single-seizure files are denoted hereafter by $\mathcal F_p^S$, namely:
$$\mathcal F_p^S\quad \text{denotes the set of resulting single-seizure files for patient $p$.}$$
\begin{figure}[H]
    \centering
    \includegraphics[width=0.5\linewidth]{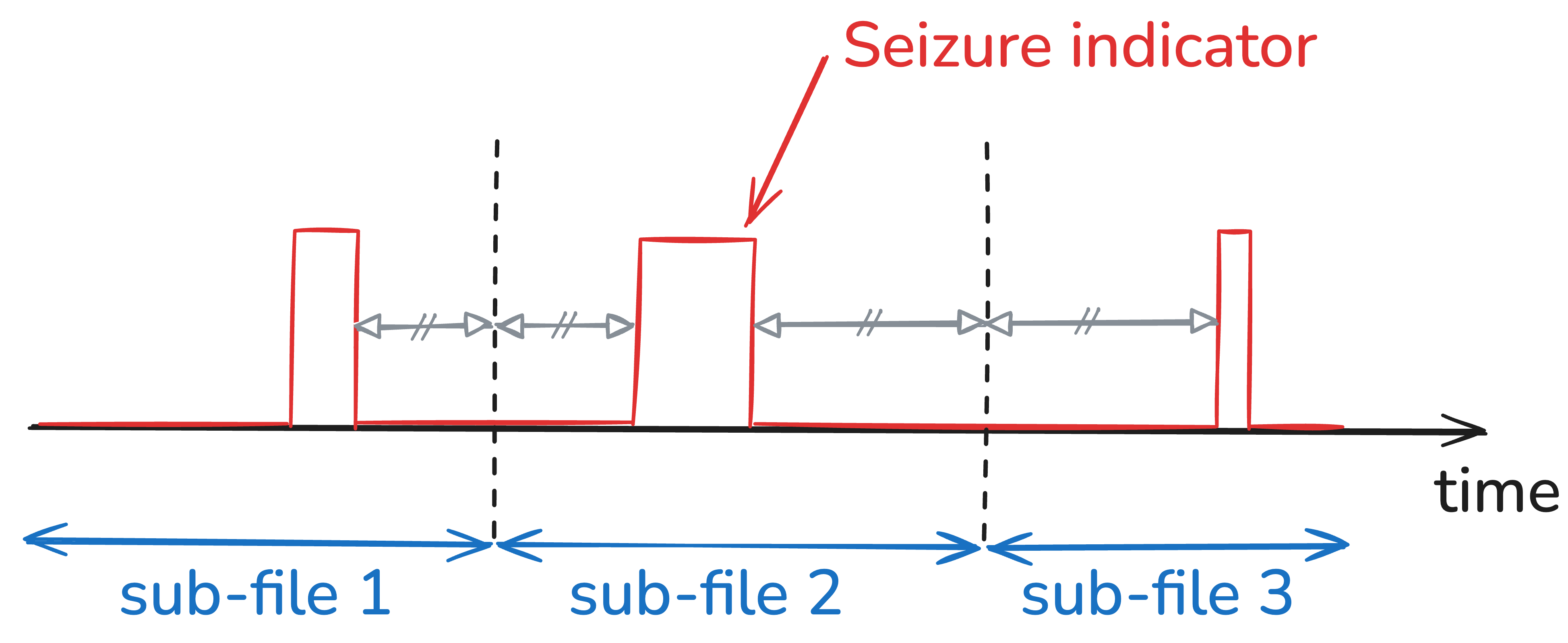}
    \caption{Files containing more than a single seizure's onset are decomposed into separate files with a single seizure each. The division instants are defined to be in the middle of the interval separating the end of a seizure and the starting of the next seizure.}
    \label{fig:couperfile}
\end{figure}
Notice that by opposition to the set of files $\mathcal F_p^h$, there is no assessment regarding the (inter/pre)-ictal character of the intervals inside the set of files in $\mathcal F_p^S$ making difficult to consider a neat definition of false alarm inside these files (see the discussion above). This is the reason why, as explained in the remainder of this paper, these files are used to compute the statistics of early warnings success/failure/(leading time) if all the seizure recorded for each patient. \\
\end{itemize}
Anticipating the presentation of the validation metrics and methodology; the idea is to characterize the normality of each sensor and for each patient $p$ using a \textbf{single healthy (interictal) file in $\mathcal F_p^h$}. Then $4$ other files in $\mathcal F_p^h$ are used to decide whether this sensor is eligible for use in early detection. Eligibility is based on the fact that over these \textit{validation} (unseen) healthy files, false alarm rate is almost $0$ in a sense that is more precisely defined in the forthcoming sections. 
\e 
Once these eligible sensors are determined, their associated residual generators are applied to the files in $\mathcal F_p^S$ in order to compute the early warning statistics over the set of seizures. The eligibility determination process is schematically shown in Figure \ref{fig:eligibility}
\e
Figure \ref{fig:train_stats} shows, for each patient, the duration (in hours) of the healthy file used in the normality characterization of sensors (training) and the duration of the healthy files used as validation files. 
\e Notice that in Figure \ref{fig:train_stats}, all the first 21 patients in the dataset are involved except patient 12 whose downloaded files have been declared to be \textit{corrupted}. 

\section{The proposed patient-specific per-channel residual generator}\label{sec:residual_gen}
In order to introduce the proposed residual generator, some definitions and notation are needed.
\subsection{Definitions \& Notation}\label{sec:defetnot}
\begin{figure}
    \centering
    \framebox{\includegraphics[width=0.8\linewidth]{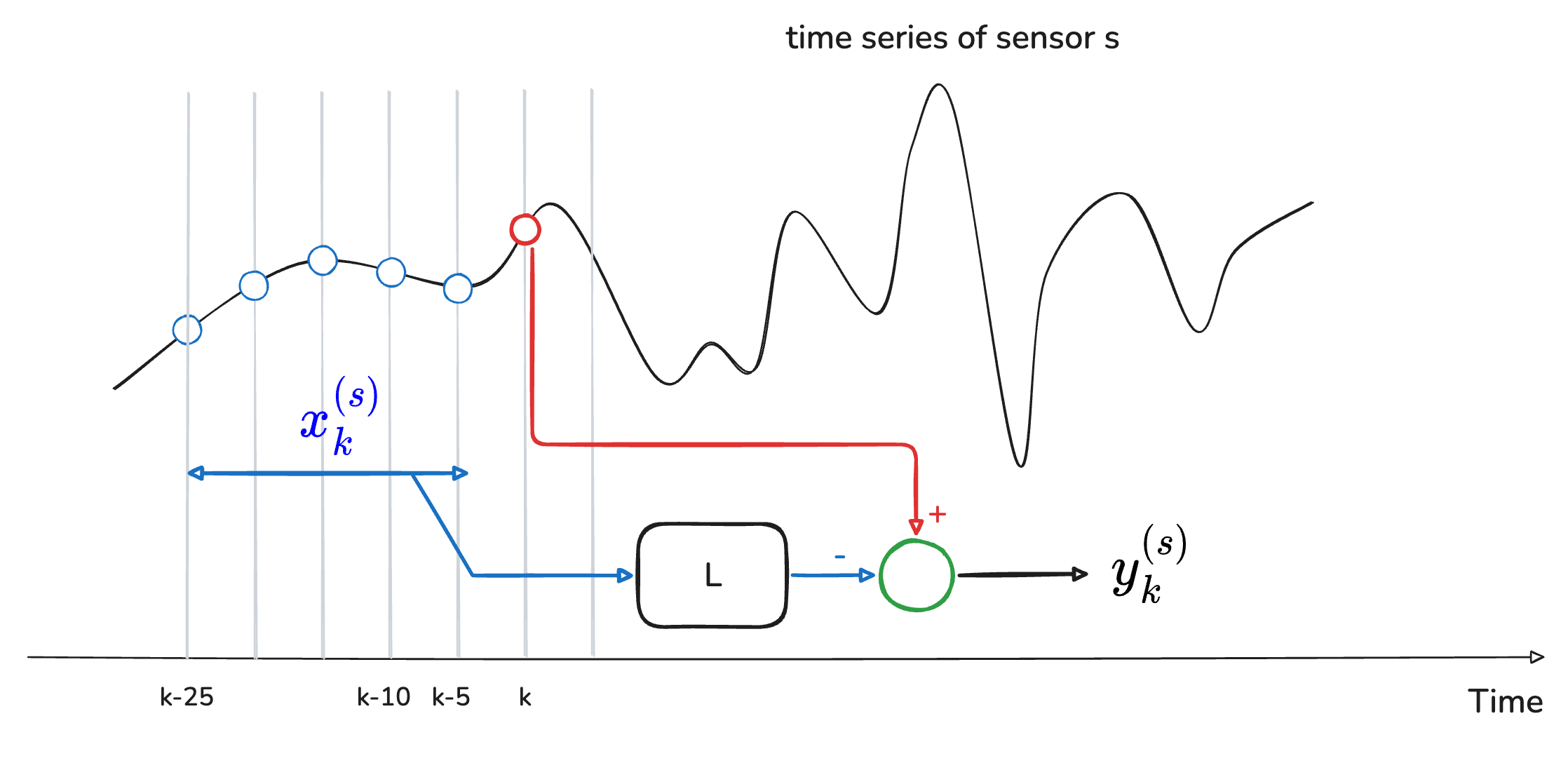}}
    \caption{definition of the features vector $x_k^{(s)}$ and the associated label $y_k^{(s)}$ at some instant $k$ from the measurements of an EEG sensor $s$.}
    \label{fig:featlabeldraw}
\end{figure}

\begin{figure}
    \centering
    \framebox{\includegraphics[width=0.8\linewidth]{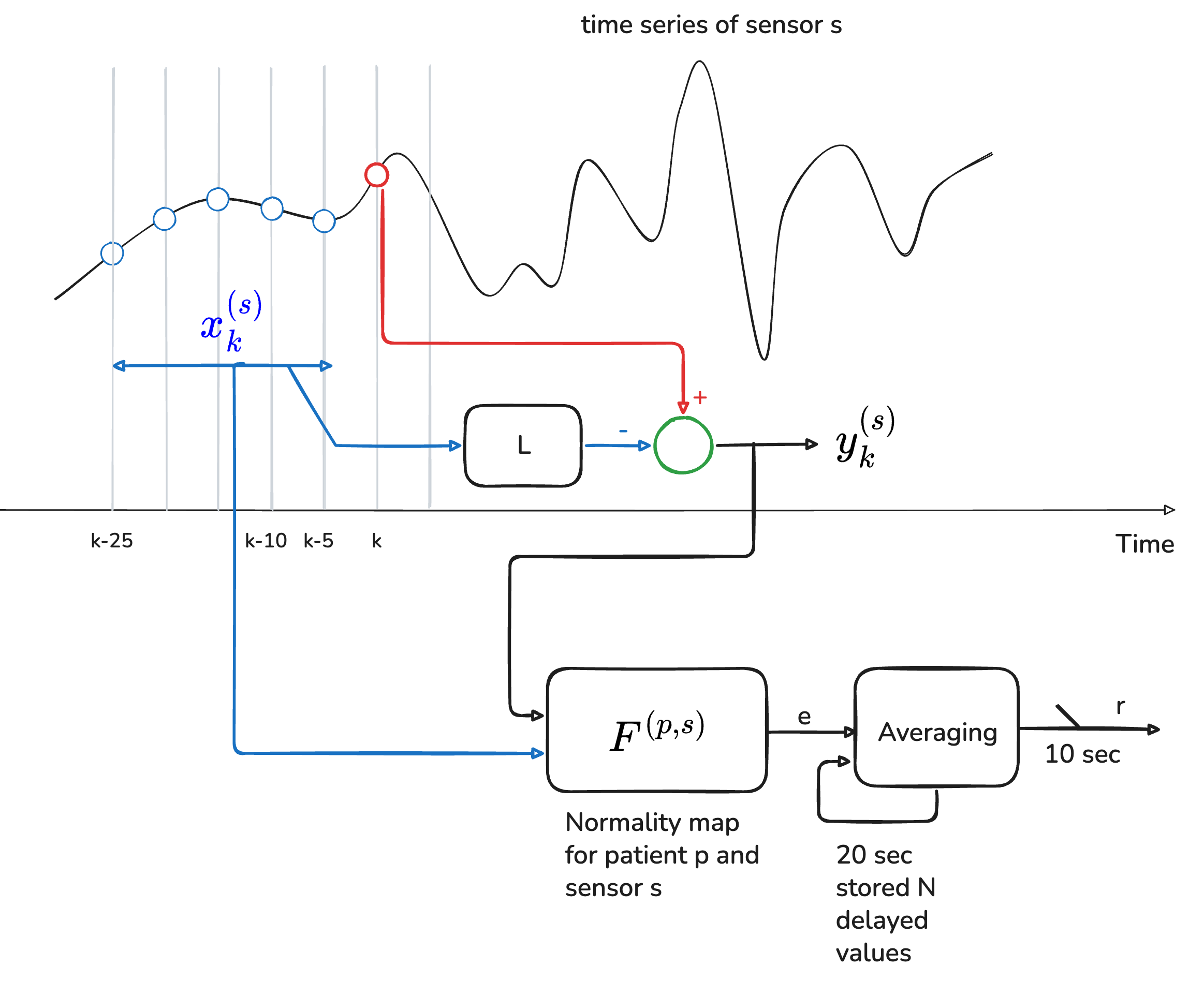}}
    \caption{The use of the identified implicit relationship $F^{(p,s)}$ for patient $p$ and sensor $s$ in the generation of the residual via averaging (20 sec) and samples holding (10 sec). This Figure extends the Figure \ref{fig:featlabeldraw} that defined the features vector and the label.}
    \label{fig:featlabeldraw_extended}
\end{figure}

Consider a patient $p\in \mathbb P$ defined by \eqref{setofpatients} and an associated file $\texttt{f}\in \mathcal F_p^h\cup \mathcal F_p^S$. For each sensor $s$ (see Figure \ref{fig:CHB-MITcrane}):
$$s\in \{\texttt{FP1-F7}, \texttt{F7-T7}, \dots, \texttt{F4-C4}, \dots\}$$ that is present in the patient's file\footnote{All sensors are not systematically available in all involved patients.} \texttt{f}, let us denote by $s_k$ the $k$-th measurement sample\footnote{Recall that a measurement of 256 Hz is used in the \texttt{CHB-MIT} dataset.}. Denote by $\bar k(\texttt{f})$ the number of samples in the file \texttt{f}. Since we are interested in interictal normality characterization for each  single sensor, it is important to define the vector of features and the associated label that will be involved in the learning and training process. The following definition describes the pair of features and label involved.
\begin{definition}\label{defxy}({\bf Features/label at instant $k$ for a sensor $s$ and a patient $p$})
    For all integer $d\in \mathbb N_\star$, all integer $m$ and a given sensor $s$, the vector of $(s,d,m)$-features at instant $k$, denoted by $x^{(s,d,m)}$ and the associated label $y_k^{(s,d,m)}$ are defined as follows:
    \begin{equation}
 x_k^{(s,d,m)}:= \begin{bmatrix} 
s_{k-m}\cr \vdots\cr  s_{k-m\times d}
\end{bmatrix} \in \mathbb R^d\qquad ;\qquad y_k^{(s,d,m)} = \mathcal N(d)\cdot \begin{bmatrix} 
{\color{MidnightBlue} s_k}\cr 
s_{k-m}\cr 
\vdots \cr 
s_{k-m\times d}
\end{bmatrix}\label{featandlabel}
\end{equation}
where $\mathcal N(d)\in \mathbb R^{d+1}$ represents the Newton's binomial coefficients vector defined by:
\begin{align*}
\mathcal N(1)&:= \begin{bmatrix} 
1& -1
\end{bmatrix}\\ 
\mathcal N(2)&:= \begin{bmatrix} 
1& -2 & 1
\end{bmatrix}\\ 
\mathcal N(3)&:= \begin{bmatrix} 
1& -3 & 3 & -1
\end{bmatrix}\\
\mathcal N(4)&:= \begin{bmatrix} 
1& -4 & 6 & -4 & 1
\end{bmatrix}\\
\mathcal N(5)&:= \begin{bmatrix} 
1& -5 & 10 & -10 & 5 & -1
\end{bmatrix}\\
\vdots\quad & \quad \vdots
\label{triangledeNewton}
\end{align*}
Notice that the last measurement, namely $s_k$ is only present in the definition of the label and not in the definition of the features vector. $\hfill \spadesuit$
\end{definition}
\noindent The rationale behind Definition \ref{defxy} is to create a regression problem in which both features and label depend only on the data related to the sensor $s$. Moreover, the definition is such that the targeted label is proportional to the discrete approximation of the $d$-th derivative of the sensor time series. For instance:\\
\begin{itemize}
\item For $d=1$, the label $y_k^{(s,1,m)}$ is defined by $y_k^{(s,1,m)}=(s_k-s_{k-m})$ while the features vector  is defined by $x_k^{(s,d,m)}:=s_{k-m}$. The question that underlies the learning process is then the following: \textit{What knowledge could one have regarding the first derivative of $s$ knowing only the current value of the sensor's measurement?}  \\
\item For $d=2$, one gets $y_k^{(s,2,m)}=s_k-2s_{k-m}+s_{k-2m}$ while the features vector is $x_k^{(s,2,m)}=(s_k, s_{k-m})$. The question that underlies the learning process becomes: \textit{What knowledge could one have regarding the second derivative of $s$ knowing the current and the previous values of the sensor's measurement?} \\
\item and so on for the higher values of $d$.\\
\end{itemize}
Notice that in the previous definition, the role of $m$ is to achieve a degree of robustness again measurement noise via the resulting under-sampling. In the remainder of the contribution the values $d=m=5$ is used, namely:\\  
\begin{center}
\tikz{
\node[rounded corners, fill=MidnightBlue!5, inner sep=6mm](Y){
\begin{minipage}{0.8\textwidth}
\color{MidnightBlue} In the remainder of the paper, the values $d=5$ and $m=5$ are used in the implementation of Definition \ref{defxy}. Therefore, the notations $x_k^{(s,d,m)}$ and $y_k^{(s,d,m)}$ of Definition \ref{defxy} are shortly replaced by $x_k^{(s)}\in \mathbb R^5$ and $y_k^{(s)}\in \mathbb R$ respectively thus omitting the reference to the never changed parameters $d=m=5$. 
\end{minipage}
};
\node[above] at(Y.north){\textbf{\sc Notation for $s$-related features and label ($n=d=5$)}};}
\end{center}
\ \\ This means that in the remainder of the paper, for a sensor $s$, the vector of features and the label at instant $k$ are defined by (see Figure \ref{fig:featlabeldraw}):
\begin{equation}
x_k^{(s)}:= \begin{bmatrix} 
s_{k-5}\cr s_{k-10}\cr \vdots\cr s_{k-25}
\end{bmatrix} \quad ;\quad y_k^{(s)}:= s_k-L^Tx_k^{(s)}\quad;\quad L={\footnotesize \begin{bmatrix} 
-5\cr +10\cr -10\cr +5\cr -1
\end{bmatrix}}
\label{defxyd5}
\end{equation}
Now obviously, for the learning process to be successful, the learning paradigm is not rigorously a standard regression problem. Indeed, being able to identify the fifth derivative of $s$ based on the previous delayed values would mean that the sensor $s$ time series are governed by some \textit{autonomous} law. Rather, the signal $s$ is a continuous answer of the brain region, viewed as a dynamic system of order 5, to an unknown sequence of excitation spikes. This principle has been exploited in \cite{MEGHNOUDJ2023106882} where a parsimonious identification of the sequence of excitation input has been performed leading to a two-features-based detection methodology for Parkinson disease. 
\e In this paper, a different path is borrowed. Indeed, in order to target a portable device with light on-line computation power, the on-line identification of the spikes times and intensity is to be avoided. The price to pay is to abandon the ambition of identifying explicit relationships in which the label $y$ stands in the left-hand side of an equality while the vector of feature $x$ appears alone in the right-hand side of the same equality. 
\e 
This explicit framework is replaced by an implicit one in which the targeted relationship takes the following form:
\begin{equation}
F(x,y)\approx 0 \label{defdeFimplicit}
\end{equation}
Namely, $y$ can no more be computed as a function of the vector of features. However, having both $x$ and $y$ from the measurement, it is possible to compute the residual of the implicit relationship. More details on the mathematical structure of the map $F$ and the way it can be parsimoniously identified from the sensor's measurements are provided in Section \ref{sec:residualGen} below. 
\e Notice that since normality is patient-specific and is defined for each sensor, the notation $F^{(p,s)}$ might be used to denote the map \eqref{defdeFimplicit} identified for sensor $s$ using the training file relative to patient $p$. When the latter is known without ambiguity, the notation $F^{(s)}$ might be used dropping the patient's index. 
\e For the time being and in order to introduce the last pieces of definitions and notation required, assume that such a map has been identified leading to the computation of a sequence of error $e_k$ for the sensor $s$ that is defined by:
\begin{equation}
e_k^{(s)}:= F(x_k^{(s)}, y_k^{(s)}) \label{defdeek}
\end{equation}
In the anomaly detection literature, it is commonly admitted that the instant-wise raw error $e_k$ should be never used without filtering in order to generate alarm on an instant-by-instant basis. Rather, a tailored aggregation of its values over some aggregating window is used. In this paper, we consider a $20$ sec aggregating window over which the averaged value of the raw error is computed leading to the so called residual at instant $k$:
\begin{equation}
r_k:= \dfrac{1}{N}\sum_{i=0}^{N-1}\left\vert e_{k-i}\right\vert\label{defder}
\end{equation}
where $N$ refers to the number of samples contained in the averaging window. \\
\begin{center}
\tikz{
\node[rounded corners, fill=MidnightBlue!5, inner sep=6mm](Y){
\begin{minipage}{0.8\textwidth}
\color{MidnightBlue} In the following sequel, the integer $N$ is taken such that the averaging window lasts 20 sec, moreover the value of the residual is examined each 10 sec to take a decision.
\end{minipage}
};
\node[above] at(Y.north){\textbf{\sc Averaging window and decision sampling period}};
}
\end{center}
\ \\ This enables to extend the scheme depicted in Figure \ref{fig:featlabeldraw} in order to incorporate the raw error generation and the averaging stage that follows as shown in Figure \ref{fig:featlabeldraw_extended}. 
\subsection{The residual generator}\label{sec:residualGen}
\begin{figure}
    \centering
    \framebox{\includegraphics[width=0.5\linewidth]{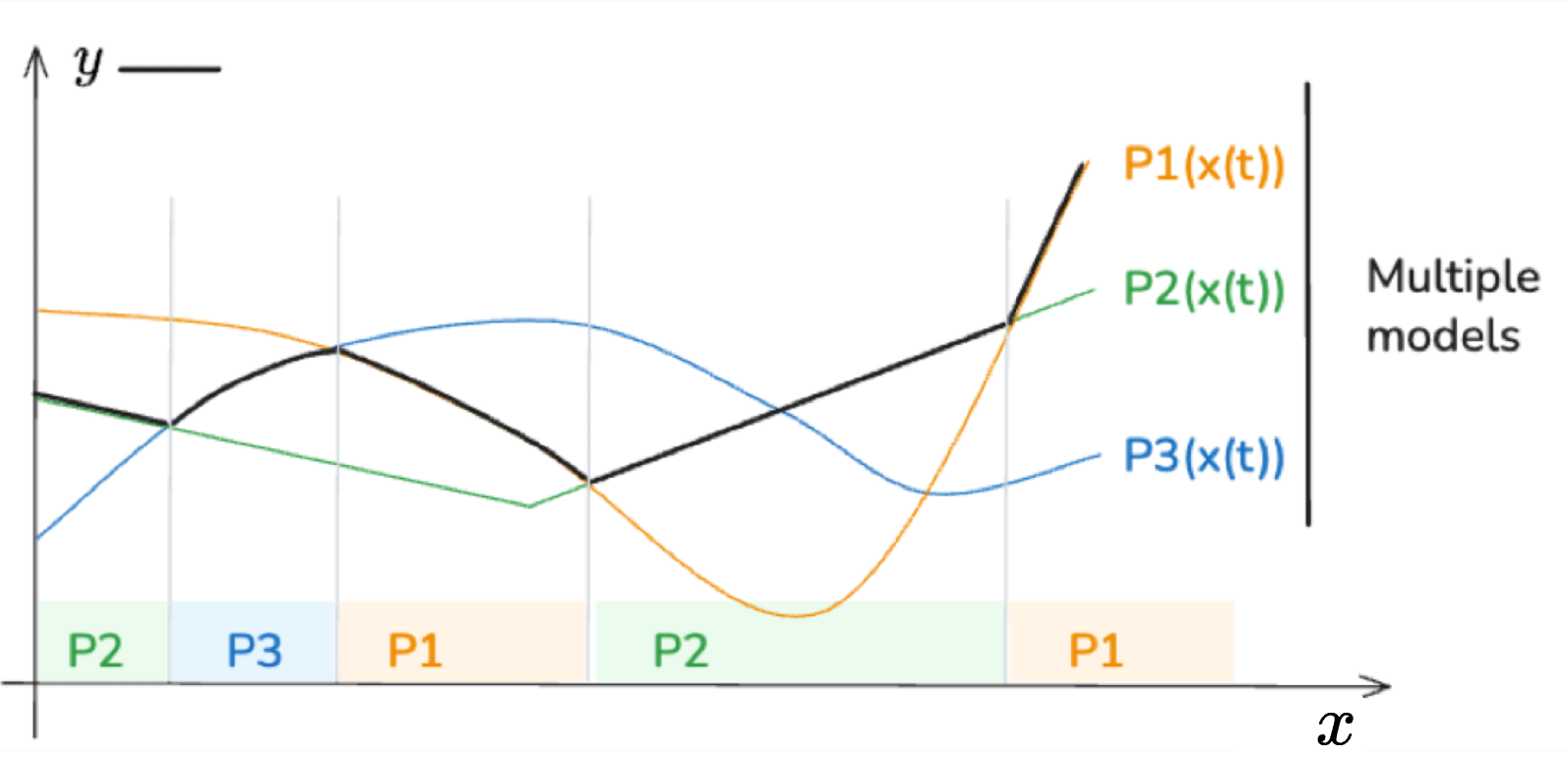}}
    \caption{Example of the implicit relationship \eqref{defdeFimplicit} in the case of a scalar feature ($d=1$) and three polynomials ($n_p=3$) involved. At each possible value of $x$, $y$ is close to at least one of the three values $P_j(x)$, $j=1,\dots,3$. }
    \label{fig:pwpol}
\end{figure}

In this section, the structure and the identification of the implicit relationship $F$ involved in \eqref{defdeFimplicit} for a pair $(x,y)$ of features vector and label is explained. As the presentation of the present section is general, the sensor-related superscript is removed from $x_k^{(s)}$ and $y_k^{(s)}$ so that the methodology can be explained for a pair $(x,y)$. The latter will later be instantiated for a specific patient and a specific sensor. This also holds for the implicit map that is denoted by $F$ rather than $F^{(s)}$.
\e 
For a features vector $x\in \mathbb R^d$ and a label $y\in \mathbb R$, the structure of the map $F:\mathbb R^d\times \mathbb R\rightarrow \mathbb R$ takes the following form:
\begin{equation}
F(x,y):= \min_{j=1}^{n_p}\left\vert y-P_j(x)\right\vert \label{structofF}
\end{equation}
where for all $j=1,\dots,n_p$, $P_j$ stands for a polynomial in the argument $x$. More precisely: 
\begin{equation}
P_j(x):= \sum_{i=1}^{n_m^{(j)}}c_i^{(j)}\phi_i^{(j)}(x)\quad ;\quad \phi_i^{(j)}(x)=\prod _{\ell=1}^{d}[x_\ell]^{p_{i\ell}^{(j)}} \label{defdesPj}
\end{equation}
in which:
\begin{itemize}
\item $j$ refers to the $j$-th polynomial involved in \eqref{structofF} 
\item $i$ refers to the $i$-th monomial involved in the definition \eqref{defdesPj} of $P_j$
\item $\ell$ refers to the component of the feature vector $x$.
\item The polynomial $P_j$ is a linear combination of the monomials $\phi_i^{(j)}$ with the coefficients $c_i^{(j)}$ for $i=1,\dots, n_m^{(j)}$.
\item Each monomial $\phi_i^{(j)}$ is the product of the components $x_\ell$, $\ell=1,\dots, d$ each of which elevated to its own defined power $p_{i\ell}^{(j)}$. \\
\end{itemize}
Notice that the degree of each monomial is defined to be the sum of all its powers while the degree of the polynomial $P_j$ is the maximum power of its monomials, namely:
\begin{equation}
\texttt{deg}[P_j]:=\max_{i=1}^{n_m^{(j)}}\Biggl[\sum_{\ell=1}^{d}p_{i\ell}^{(j)}\Biggr] \label{defdedegPj}
\end{equation}
The cardinality of the implicit map $F$ defined by \eqref{defdeFimplicit} refers hereafter to the total number of monomials involved in the definition of the set of $n_p$ polynomials that contribute to its definition, namely:
\begin{equation}
\texttt{card}[F] := \sum_{j=1}^{n_p}n_m^{(j)} \label{defdecard}
\end{equation}
which measures the complexity of the underlying model. 
\e Figure \ref{fig:pwpol} helps better understanding the meaning of the implicit characterization. This figure shows the case where $d=1$ and $n_p=3$ which represents a scalar feature and a scalar label which are linked by a relationship involving three polynomials. This figure shows how for any feature's value, the label value is given by one of the three involved polynomials. In particular, while there is no way to \textit{guess} the value of $y$ for a given $x$ (as there are three equally legitimate values, namely $P_1(x)$, $P_2(x)$ and $P_3(x)$), it is possible, however, based on the measured pair $(x,y)$, to compute the residual of the implicit relationship by taking the minimum distance between the measured $y$ and the three values provided by $P_j(x)$, $j=1,\dots,3$ which is precisely the definition given by \eqref{structofF}. 
Now assuming that such an implicit relationship \eqref{defdeFimplicit} has been identified, which takes the form \eqref{structofF}, using a seizure-free (interictal) file, the normality raw error \eqref{defdeek} as well as the final residual \eqref{defder} can be computed and used in potential early warning of epileptic seizures. 
\e In order to design the implicit map $F$ defined by \eqref{structofF}, the efficient algorithm proposed in \cite{alamir-staubli-2025} is used hereafter. This algorithm has been validated on the problem of anomaly detection in industrial manipulator robots. It has been also used to address a benchmark on context-dependent parametric anomaly \cite{alamir:hal-05533907} using the publicly available datasets \cite{mazen_alamir_bench_2025_anomalydetection}. The same structure and algorithm has been recently used in order to design an event-related anomaly detection in operation room using anaesthesia-related medical sensors outputs \cite{alamir:hal-05520250}. 
\begin{remark}
\em 
    The fact that a general purpose framework that has been already successfully applied to so many different domains, is used to characterize the per-channel interictal normality of EEG sensors outputs is one of the appealing features of the present contribution. Indeed, many of the related works focus on  synchrony-related changes that appears prior to seizure onsets.  These changes involve modification of the relative behaviour of different EGG channels. By opposition, the per-channel characterization proposed in the present contribution reveals potential channel-specific modifications of the inherent dynamics that characterize the answer of each EEG channel to the unknown excitation spikes it is submitted to. 
\end{remark}
\begin{remark}
\em
    Regarding the underlying mathematical structure that is piece-wise polynomial, it is worth mentioning that the majority of Deep Neural Networks are simply piece-wise affine relationships (whatever how deep they are) which is simply a particular case of the structure used in this work if we leave aside the implicit non predictive character of the relationship. Moreover, while explicit DNNs architectures might not be able to capture the underlying invariants when operating in a regression-based paradigm, the implicit structure might capture a wider class of relationships when no prediction is needed but only residual generation as explained above\footnote{It happens, as it is shown in the evaluation section, that the degree of the polynomials needed to characterize the normality of interictal EEG signals is simply 1 meaning that normality can be characterized via implicit piece-wise affine relationships. Nevertheless, the discussion keeps a general scope as higher degrees might be needed for other kind of medical sensors' normality characterization. That is the reason why the formal definitions use general polynomials which are not necessarily affine in the features vector.}.
\end{remark}

\section{Evaluation of the early warning system on the \texttt{CHB-MIT} dataset}\label{sec:evaluation}
In this section, the application of the residual generation method described in the previous sections to the epilepsy dataset described in Section \ref{sec:dataaset} is examined. Nevertheless, since the evaluation methodology drastically differs from what is commonly done in the literature, this methodology is first justified and explained before the results are exposed. 
\subsection{Evaluation methodology}\label{sec:evmeth}
Some of the aspects of the evaluation methodology have been already sketched in Section \ref{sec:dataaset}. In particular, the concept of \textit{sensors eligibility}. In this section, the whole evaluation methodology is explicitly detailed for the sake of completeness building on the now-available definition of the normality characterization implicit piece-wise relationships. The presentation that follows assumes that one is working on the dataset related to a single specific patient, denoted by $p$. The whole process is to be repeated for all patients. 
\subsection{The whole process description for a patient $p$}
\begin{figure}
    \centering
    \includegraphics[width=0.48\linewidth]{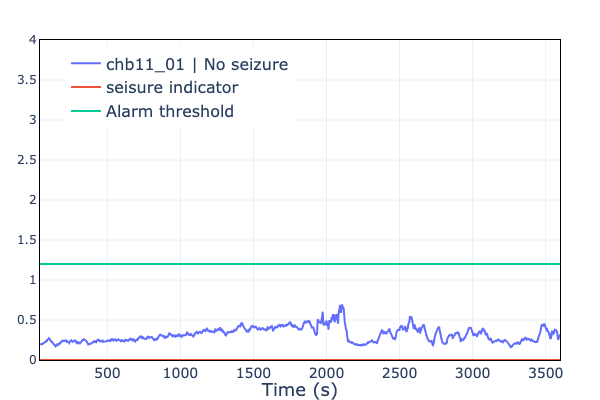}
    \includegraphics[width=0.48\linewidth]{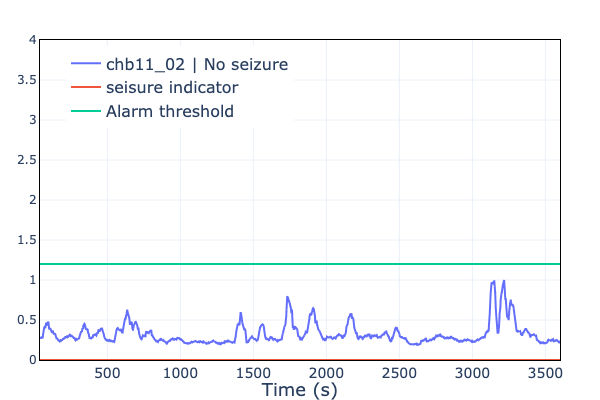}
    \includegraphics[width=0.48\linewidth]{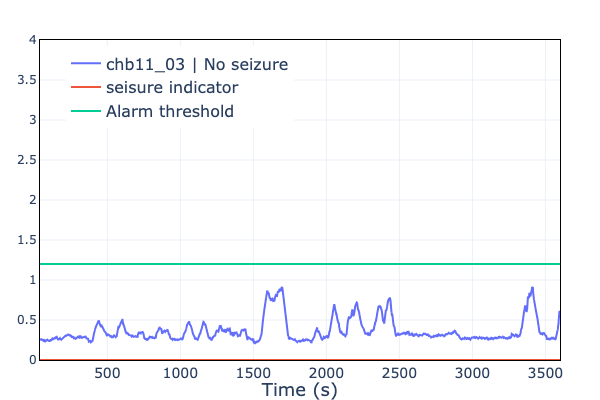}
    \includegraphics[width=0.48\linewidth]{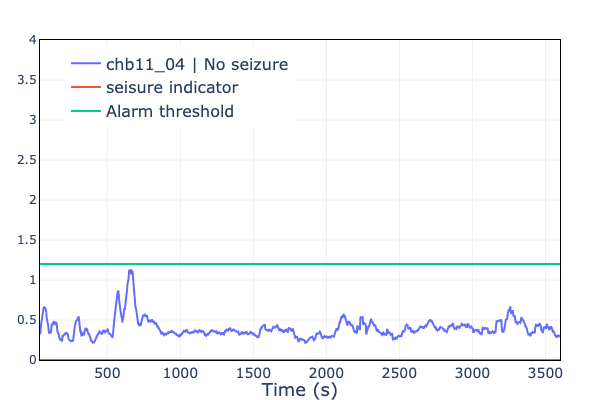}
    \includegraphics[width=0.48\linewidth]{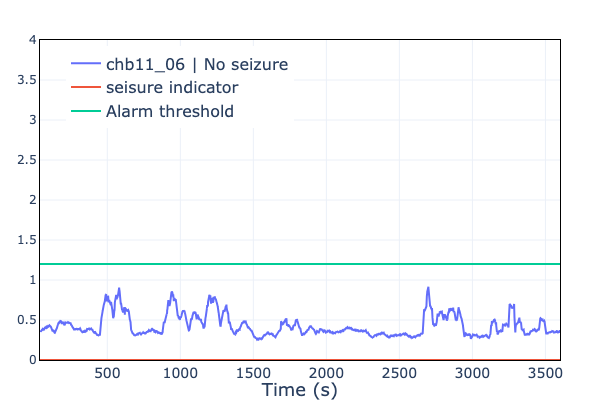}
    \includegraphics[width=0.48\linewidth]{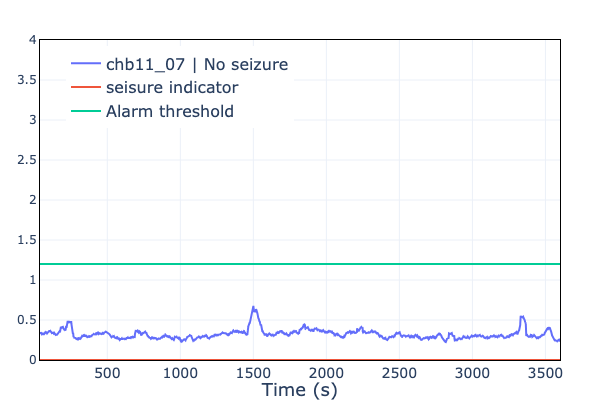}\ \\
    -------- \ \\
    \includegraphics[width=0.48\linewidth]{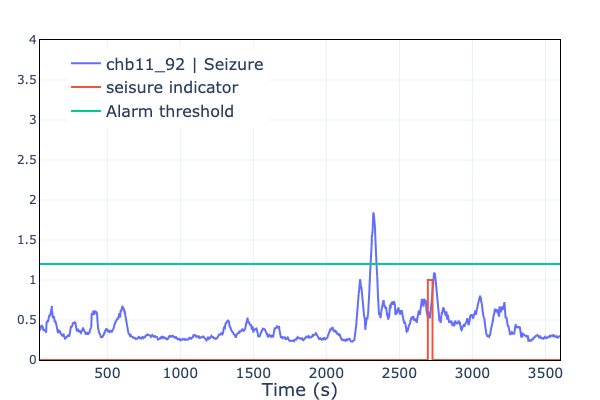}
    \includegraphics[width=0.48\linewidth]{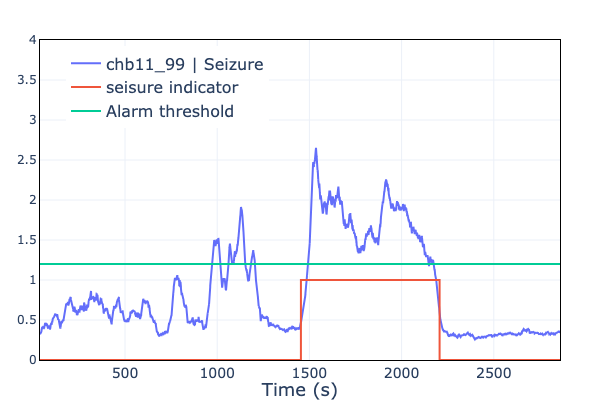}
    \caption{\noindent Examples of residuals corresponding to sensor \text{\bf T7-P7} for patient \text{\bf chb11} for 6 interictal files and two files with seizures. The model is trained on the only file named \text{\bf chb11\_01.edf} (First top-left file).}
    \label{fig:curveschb11}
\end{figure}

\begin{figure}
    \centering
    \includegraphics[width=0.48\linewidth]{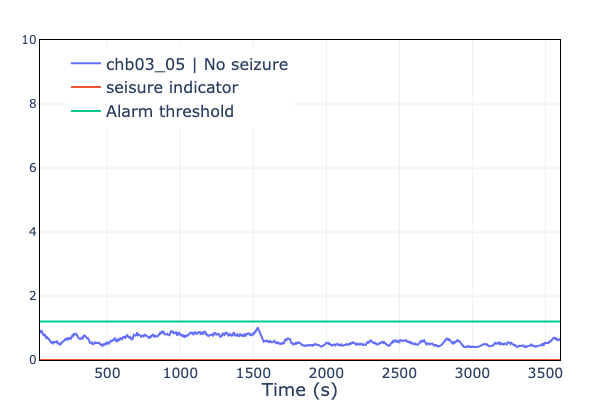}
    \includegraphics[width=0.48\linewidth]{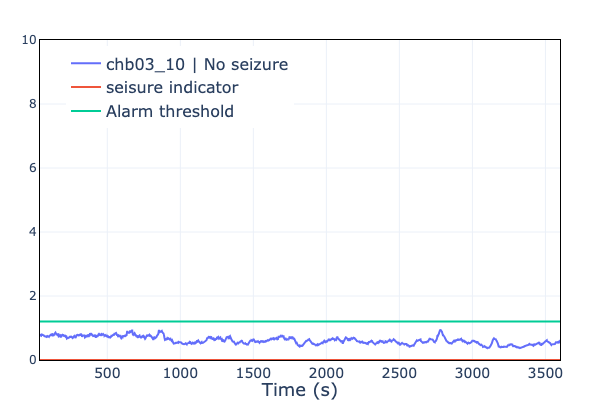}
    \includegraphics[width=0.48\linewidth]{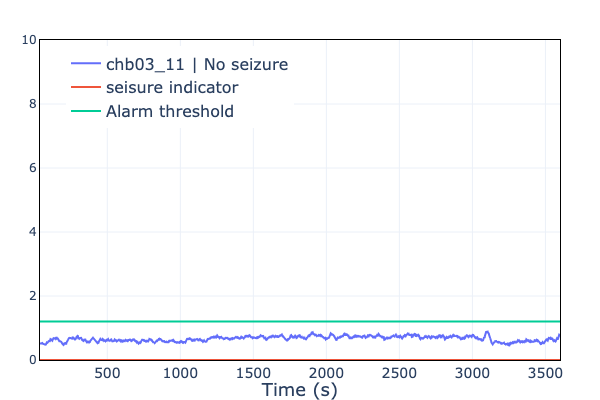}
    \includegraphics[width=0.48\linewidth]{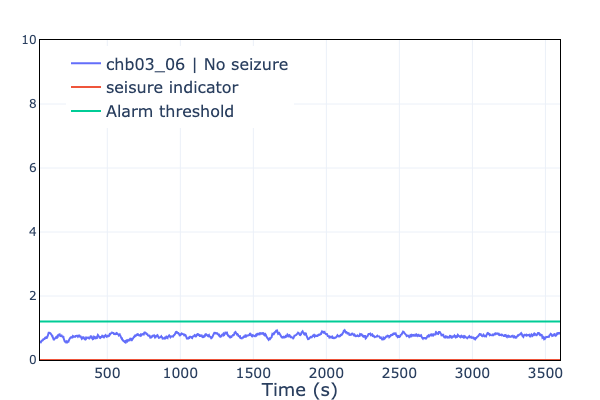}
    \includegraphics[width=0.48\linewidth]{images/fig-chb03_06.png}
    \includegraphics[width=0.48\linewidth]{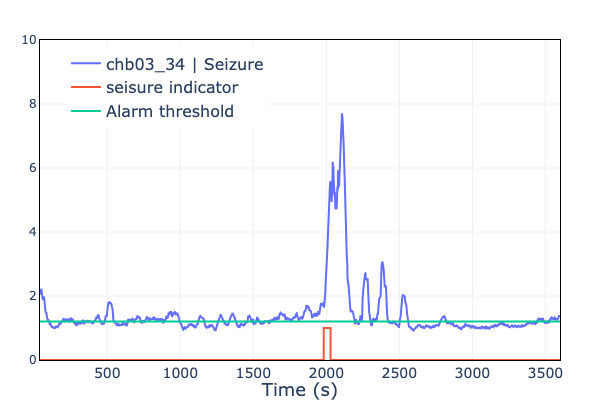}
    \includegraphics[width=0.48\linewidth]{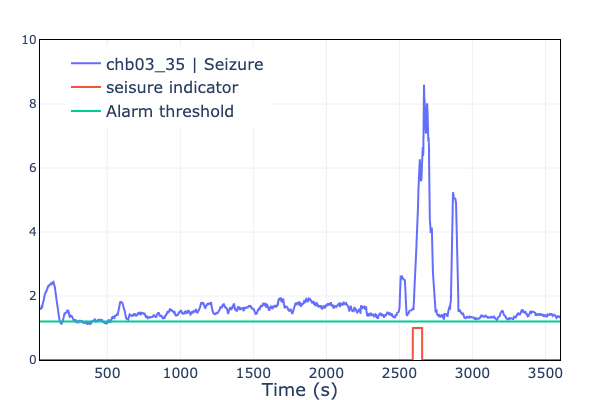}
    \includegraphics[width=0.48\linewidth]{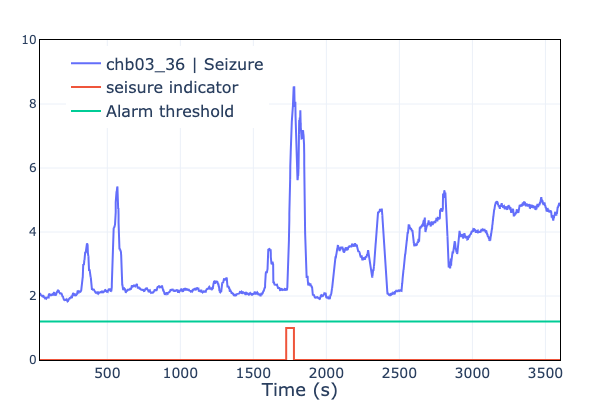}
    \caption{\noindent Examples of residuals corresponding to sensor \text{\bf FZ-CZ} for patient \text{\bf chb03} for 5 interictal files and three files with seizures. The model is trained on the only file named \text{\bf chb03\_05.edf} (First top-left file).}
    \label{fig:curveschb03}
\end{figure}

\begin{figure}
    \centering
    \includegraphics[width=0.48\linewidth]{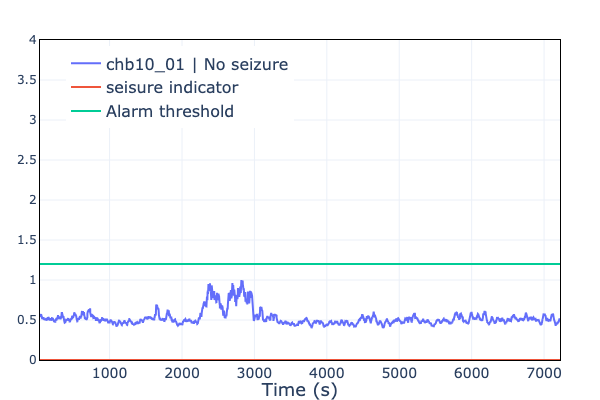}
    \includegraphics[width=0.48\linewidth]{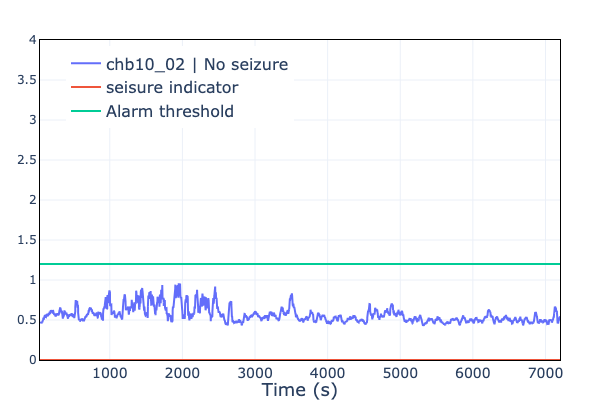}
    \includegraphics[width=0.48\linewidth]{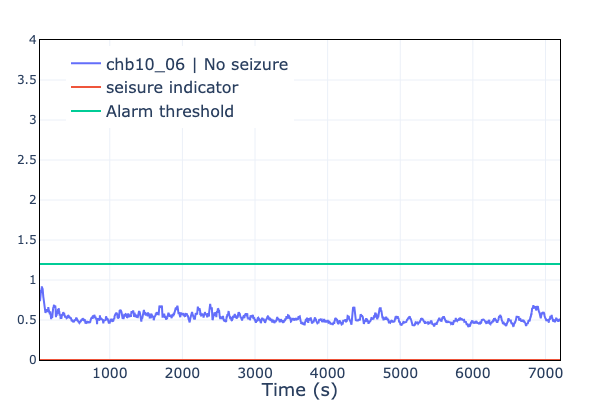}
    \includegraphics[width=0.48\linewidth]{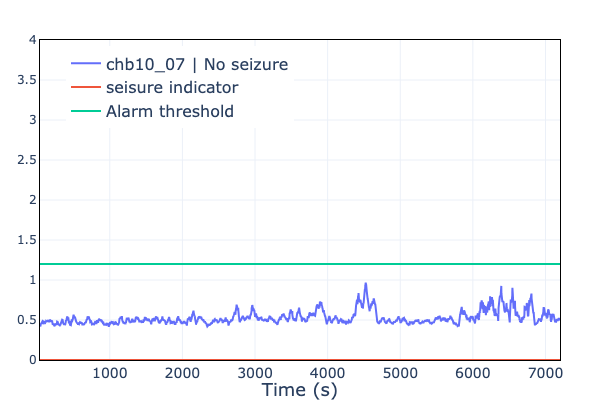}
    \ \\ ------ \\
    \includegraphics[width=0.48\linewidth]{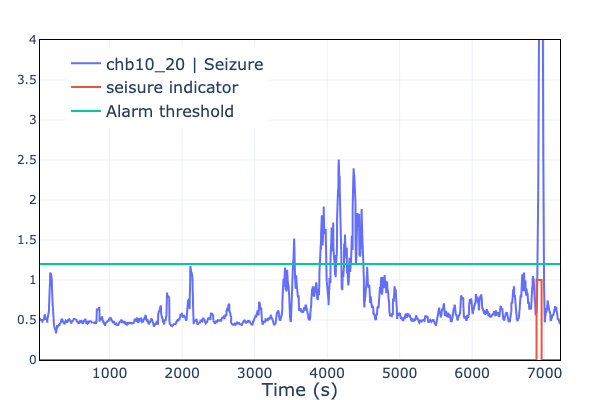}
    \includegraphics[width=0.48\linewidth]{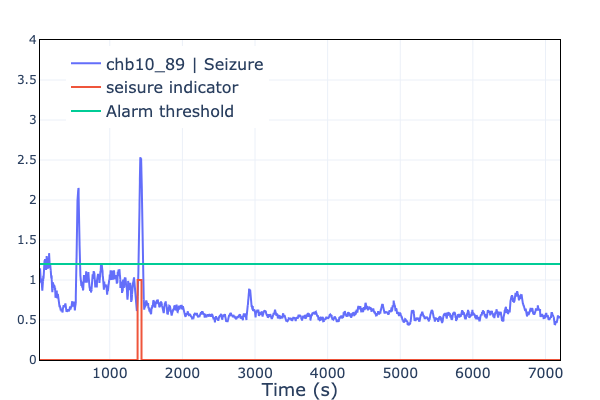}
    \includegraphics[width=0.48\linewidth]{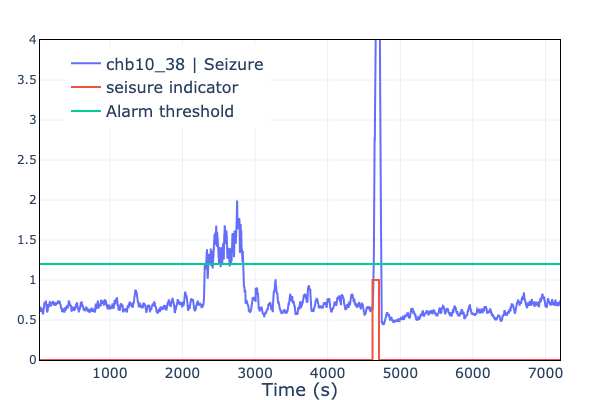}
    \includegraphics[width=0.48\linewidth]{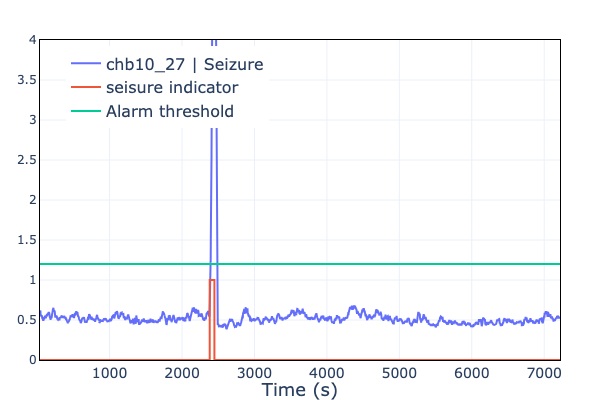}
    \caption{\noindent Examples of residuals corresponding to sensor \text{\bf C3-P3} for patient \text{\bf chb10} for 4 interictal files and three files with detected seizures and one file with non detected seizure. The model is trained on the only file named \text{\bf chb10\_01.edf} (First top-left file).}
    \label{fig:curveschb10}
\end{figure}

\begin{figure}
    \centering
    \includegraphics[width=0.48\linewidth]{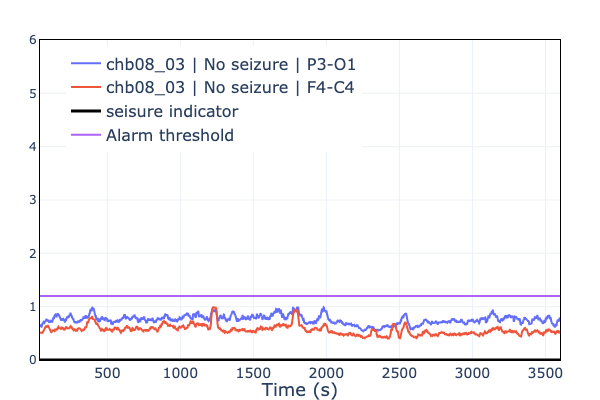}
    \includegraphics[width=0.48\linewidth]{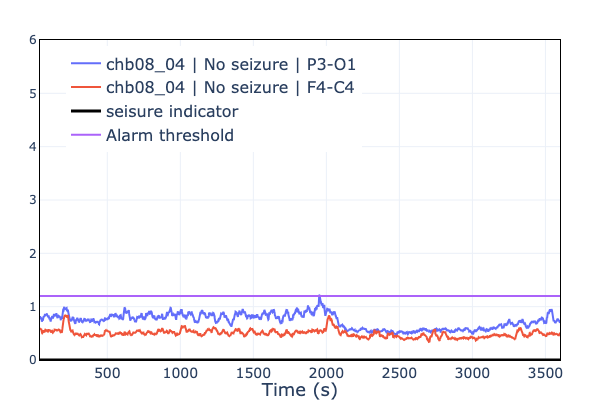}
    \includegraphics[width=0.48\linewidth]{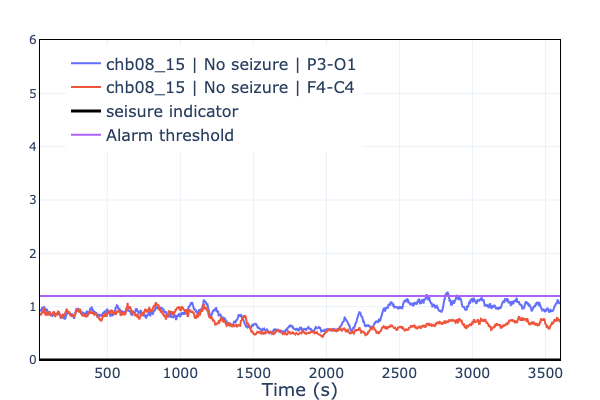}
    \includegraphics[width=0.48\linewidth]{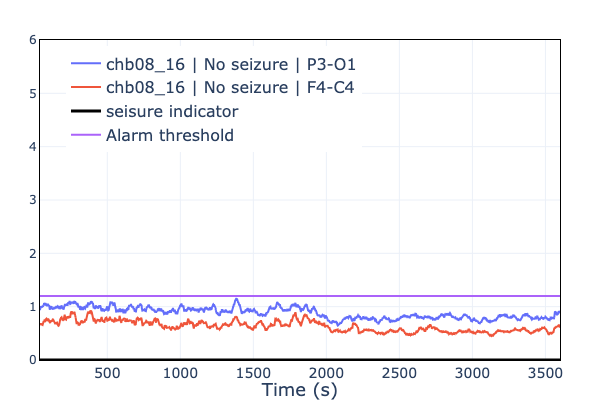}
    \ \\ ------ \ \\
    \includegraphics[width=0.48\linewidth]{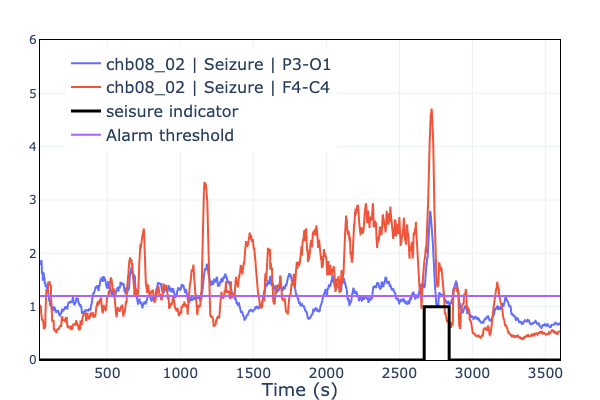}
    \includegraphics[width=0.48\linewidth]{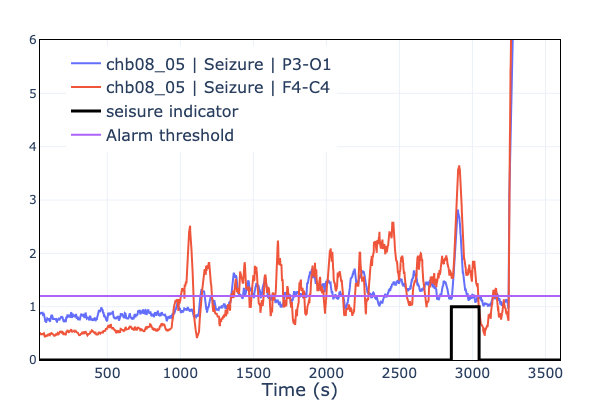}
    \includegraphics[width=0.48\linewidth]{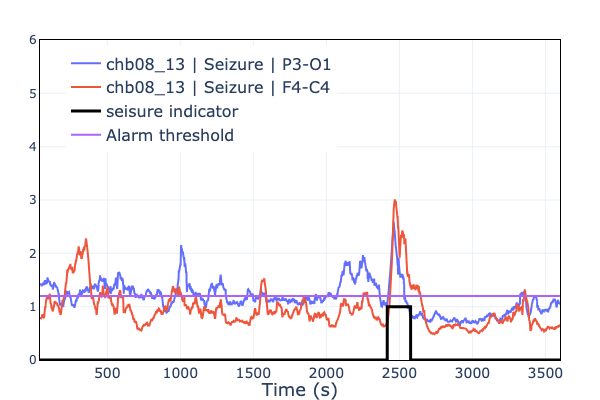}
    \includegraphics[width=0.48\linewidth]{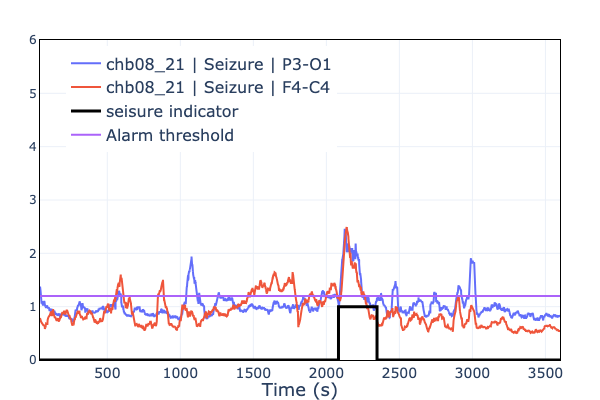}
    \caption{\noindent Examples of residuals corresponding to sensors \text{\bf P3-O1} and \text{\bf F4-C4} for patient \text{\bf chb08} for 4 interictal files and 4 files with detected seizures. The model is trained on the only file named \text{\bf chb08\_03.edf} (First top-left file).}
    \label{fig:curveschb19}
\end{figure}

\begin{figure}
    \centering
    \includegraphics[width=0.48\linewidth]{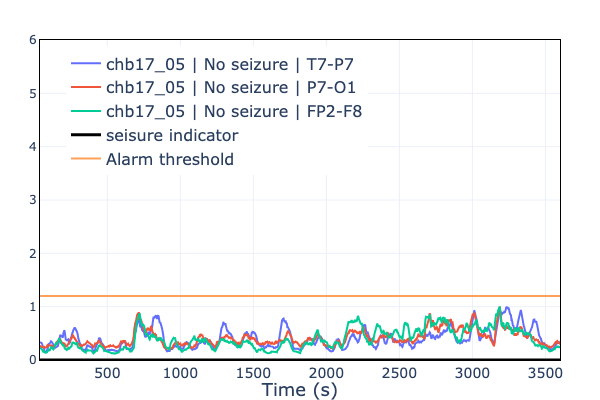}
    \includegraphics[width=0.48\linewidth]{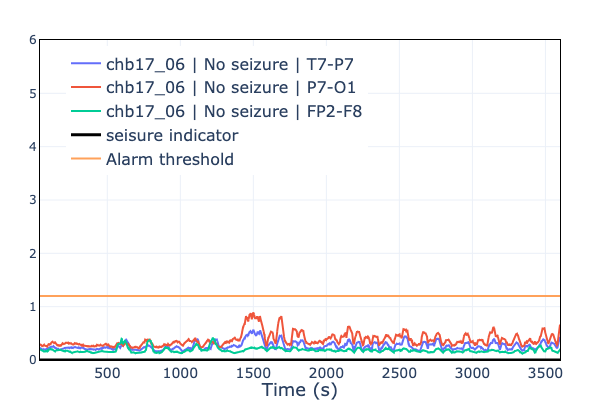}
    \includegraphics[width=0.48\linewidth]{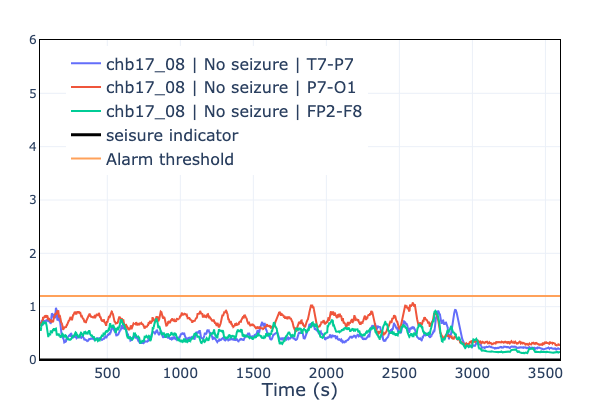}
    \includegraphics[width=0.48\linewidth]{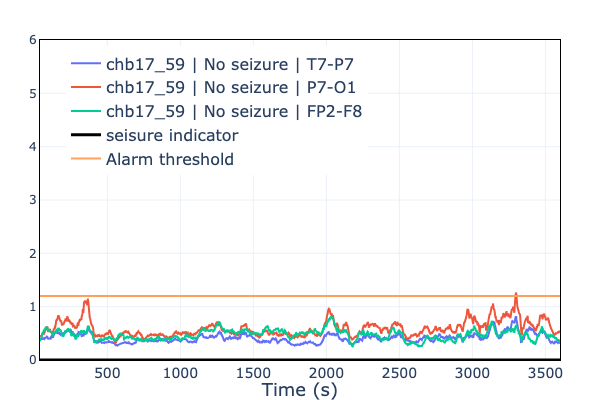}
    \ \\ ----- \ \\
    \includegraphics[width=0.48\linewidth]{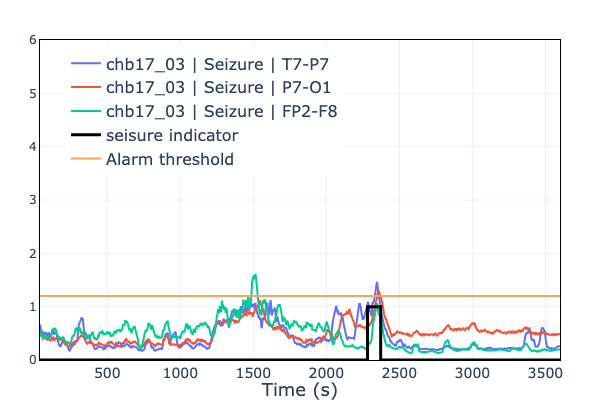}
    \includegraphics[width=0.48\linewidth]{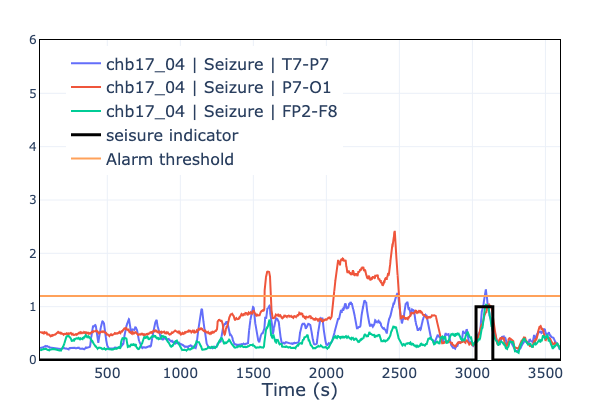}
    \caption{\noindent Examples of residuals corresponding to sensors \text{\bf T7-P7}, \text{\bf P7-O1} and \text{\bf FP2-F8} for patient \text{\bf chb17} for 4 interictal files and two files with detected seizures . The model is trained on the only file named \text{\bf chb17\_05.edf} (First top-left file).}
    \label{fig:curveschb17}
\end{figure}

The process involves the steps described below. For the sake of clarity, the results on the 20 patients involved in the study are progressively given and commented in the flow of the process explanation and as soon as the part of the process they illustrate is discussed. \\
\begin{description}
    \item[Preparing working files] \e In this step, the \texttt{edf} files related to patient $p$ are downloaded. More precisely, all the datasets containing seizures are collected forming the set of files $\mathcal F_p^S$. Moreover, five files inside the set $\mathcal F_p^h$ of seizure-free (interictal) files are also collected. The first file of the latter is used as training file, namely the file used in fitting the piece-wise polynomial model of interictal normality for the sensors and for this specific patient. Recall that Figure \ref{fig:train_stats} provides the duration of the training file compared to the total duration of seizure-free validation files used for each patient. \\
    \item[Preparing training data] \e In this step, the training file mentioned in the previous step is spanned in order to collect samples of the features vector and the associated label as defined by \eqref{defxyd5} \textbf{for each sensor $s$} contained in the training data for this specific patient. Let us denote by $X^{(s)}$ and $y^{(s)}$ the matrix of features and the associated vector of label for sensor $s$. \\
    \item[Fitting a normality model for each sensor $s$] \e
    These pairs $(X^{(s)}, y^{(s)})$ are then used by the algorithm described in \cite{alamir-staubli-2025} in order to fit an implicit piece-wise polynomial model of interictal normality of each sensor $s$ contained in the training data for this patient. Recall that fitting a normality model for a sensor $s$ amounts at finding the following parameters: \\
    \begin{itemize}
\item A number $n_p$ of polynomials $P_j$, $j\in \{1,\dots,n_p\}$.
\item The power matrix defining the selected monomial as shown in \eqref{defdesPj}, namely:
\begin{equation}
\texttt{Power}_j := \begin{bmatrix} 
p_{i\ell}^{(j)}
\end{bmatrix}_{(i,\ell) \in \{1,\dots,n_m^{(j)}\}\times \{1,\dots,5\}}  \label{defdepowerj}
\end{equation}
where the number of rows is equal to the number of monomials resulting from the fitting process while the number of columns is equal to $d=5$.
\item The vector of coefficients $c\in \mathbb R^{n_m^{(j)}}$ associated to these monomials \\ 
\end{itemize}
Notice that the fitting algorithm \cite{alamir-staubli-2025} takes the maximum degree of the polynomials $P_j$ as a user-defined input parameters. This is taken equal to $1$ in the results shown below. This means that we are seeking implicit piece-wise \textbf{affine} relationships $F$. This is because this showed sufficient to achieve a high fitting precision. 
\e As an example of how tight is the resulting implicit relationship, Figure \ref{fig:fit-example} shows the quality of the fitted relationship by showing the true measurement recorded on channel \texttt{CZ-PZ} for patient \texttt{chb01} along the training file \texttt{chb01\_01.edf}. The figure shows the results for the whole file (top-left subplot) followed by three specific zooms for better readability. The plotted lines are the true measurement of the sensor \texttt{CZ-PZ}, the profile of the closest values among the three ($n_p=3$) polynomials found by the fitting algorithm as well as the error between the latter two time series. 
\e 
Table \ref{tab:df_stat_card} shows the statistics (over the different sensors involved) of the number of polynomial $n_p$ and the cardinality of the models as defined by \eqref{defdecard}. It also shows the maximum of these two quantities among patients and sensors altogether. These results show a rather stable set of characteristics among patients and among sensors. 
\e 
\begin{center}
\tikz{
\node[rounded corners, fill=MidnightBlue!5, inner sep=6mm](Y){
\begin{minipage}{0.6\textwidth}
\color{MidnightBlue} At the end of this fitting process for patient $p$, one disposes, for each sensor $s$ of a computable map $F_p^{(s)}$ such that the interictal normality associated to that sensor, at instant $k$, is associated to \textit{small} values of $F_p^{(s)}(x_k^{(s)},y_k^{(s)})$.
\end{minipage}
};
\node[above] at(Y.north){\textbf{\sc Meaning of the fitted models}};
}
\end{center}
\ \\ Now the concept of \textit{small values} is rather fuzzy. The following step makes it more rigorously defined. \\
\begin{figure}
\begin{center}
\includegraphics[width=0.48\textwidth]{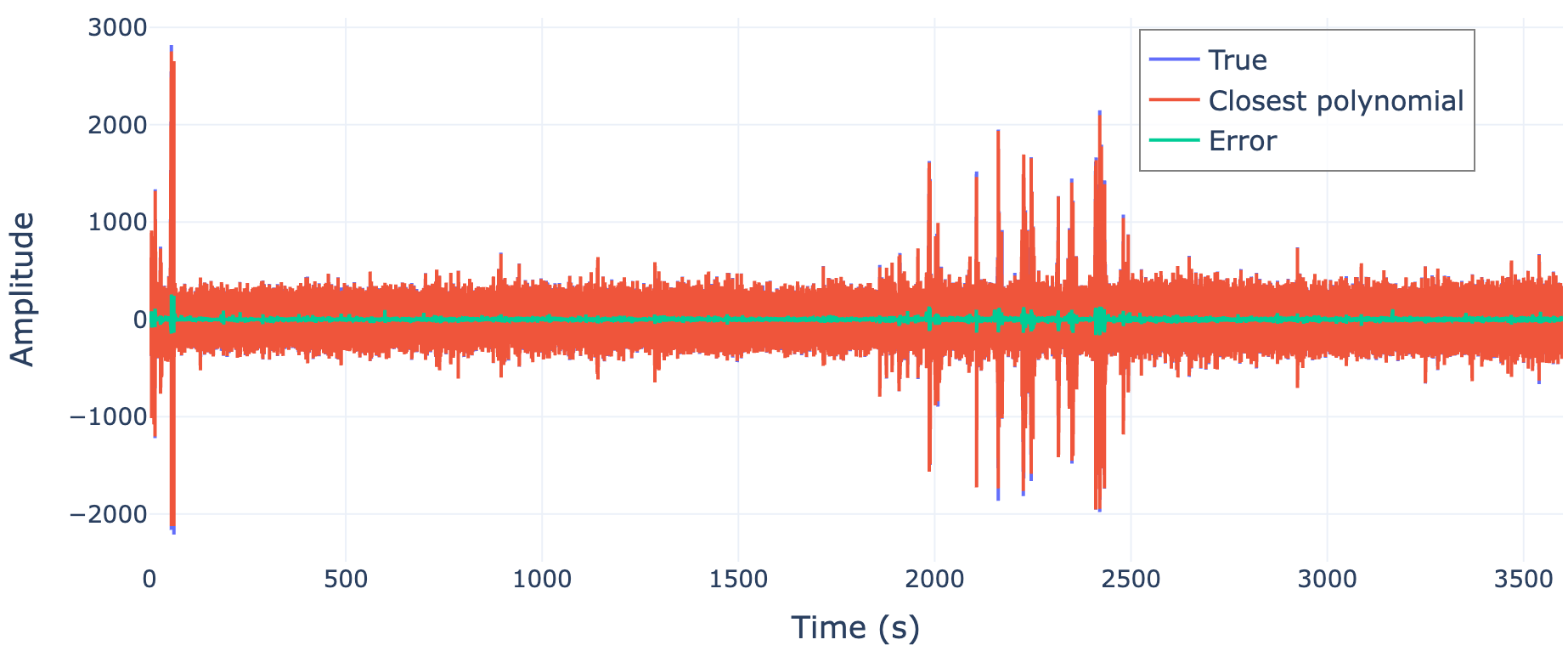} 
\includegraphics[width=0.48\textwidth]{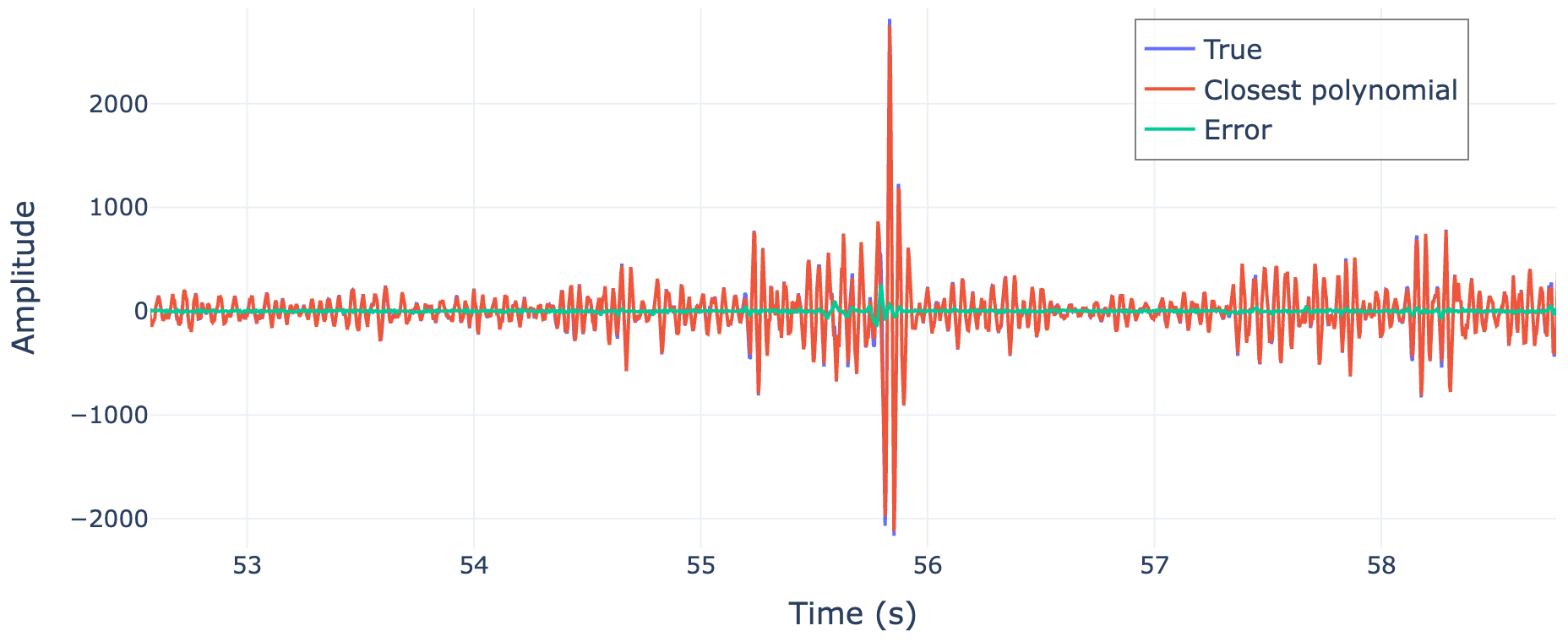} \ \\
\includegraphics[width=0.48\textwidth]{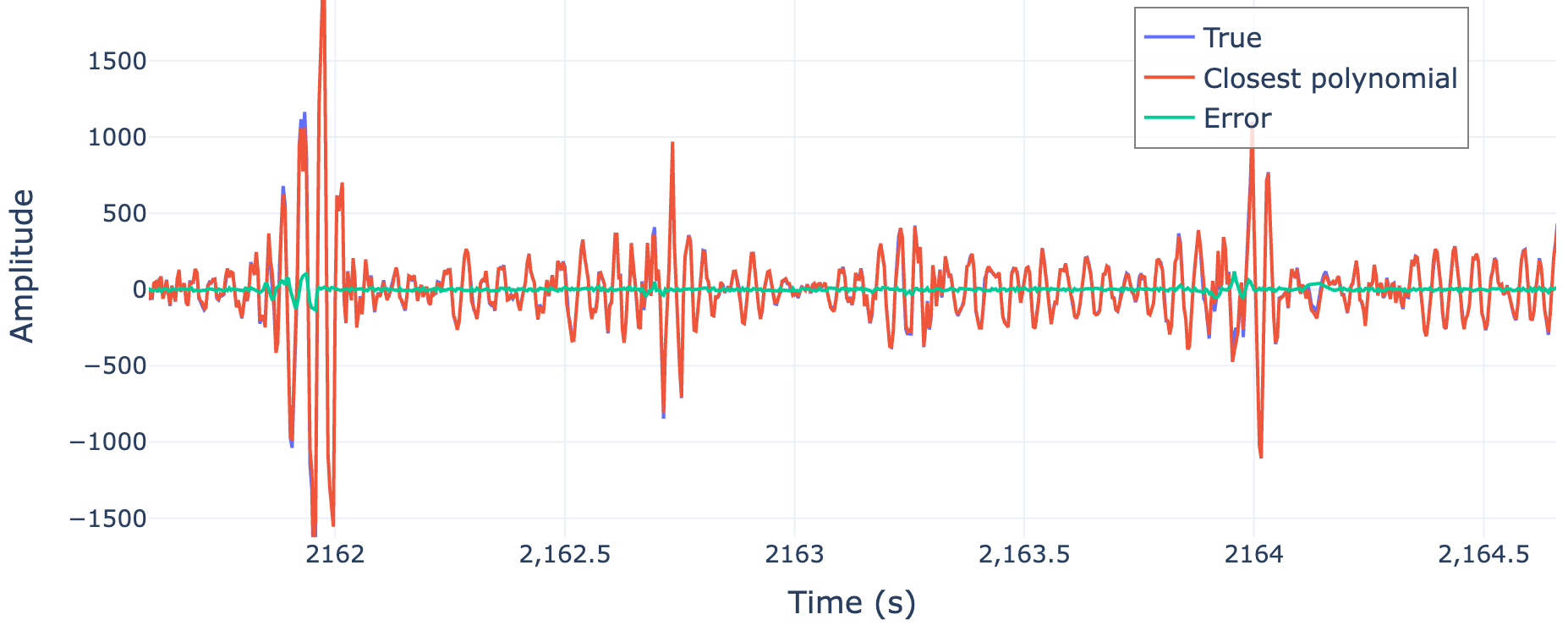} 
\includegraphics[width=0.48\textwidth]{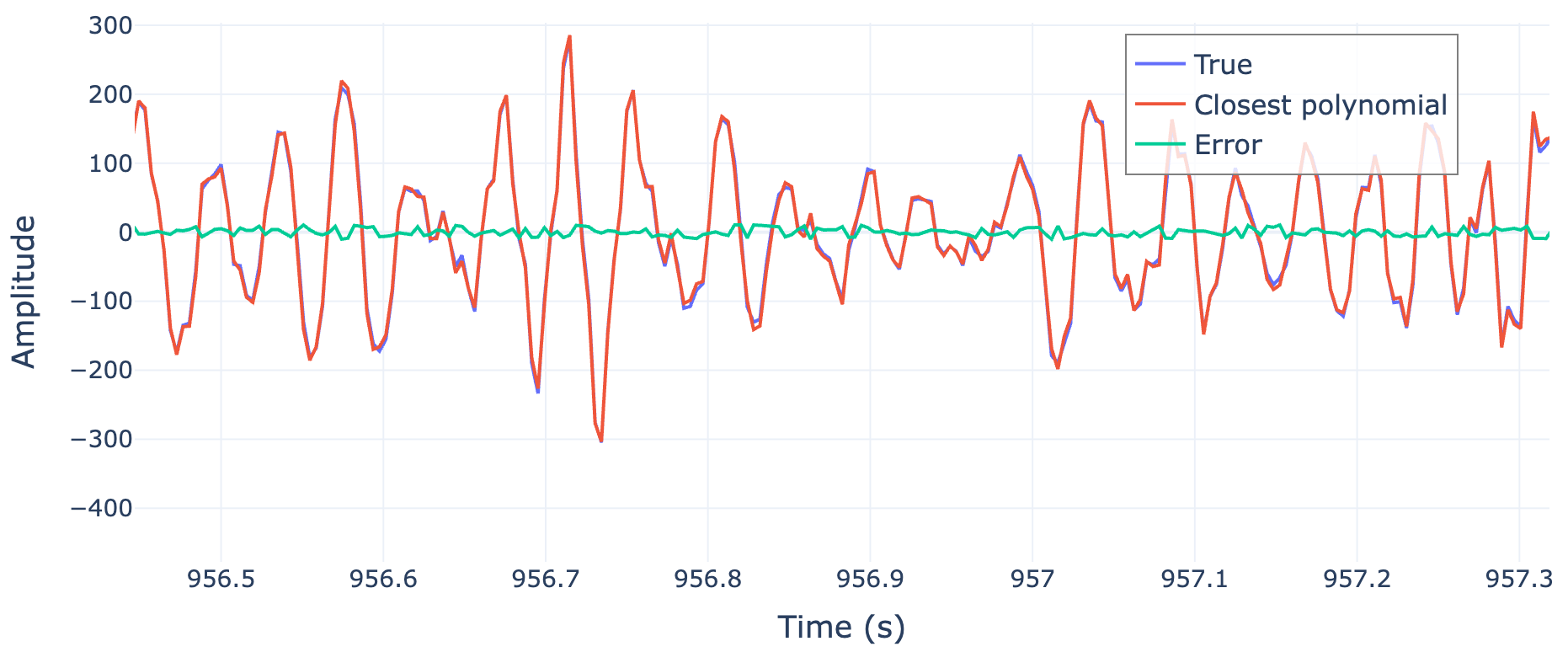} 
\end{center}
\caption{Fitting results for the training datafile \texttt{chb01\_01.edf} of patient \texttt{chb01} for the sensor \texttt{CZ-PZ}. (top-left) the whole training file. (Other subplots) different zoomed views showing the quality of the fit with a piece-wise affine model involving only three polynomials ($n_p=3$) involving less than 18x parameters as shown in Table \ref{tab:df_stat_card}.}\label{fig:fit-example}
\end{figure}
\begin{figure}
\begin{center}
\includegraphics[width=0.8\textwidth]{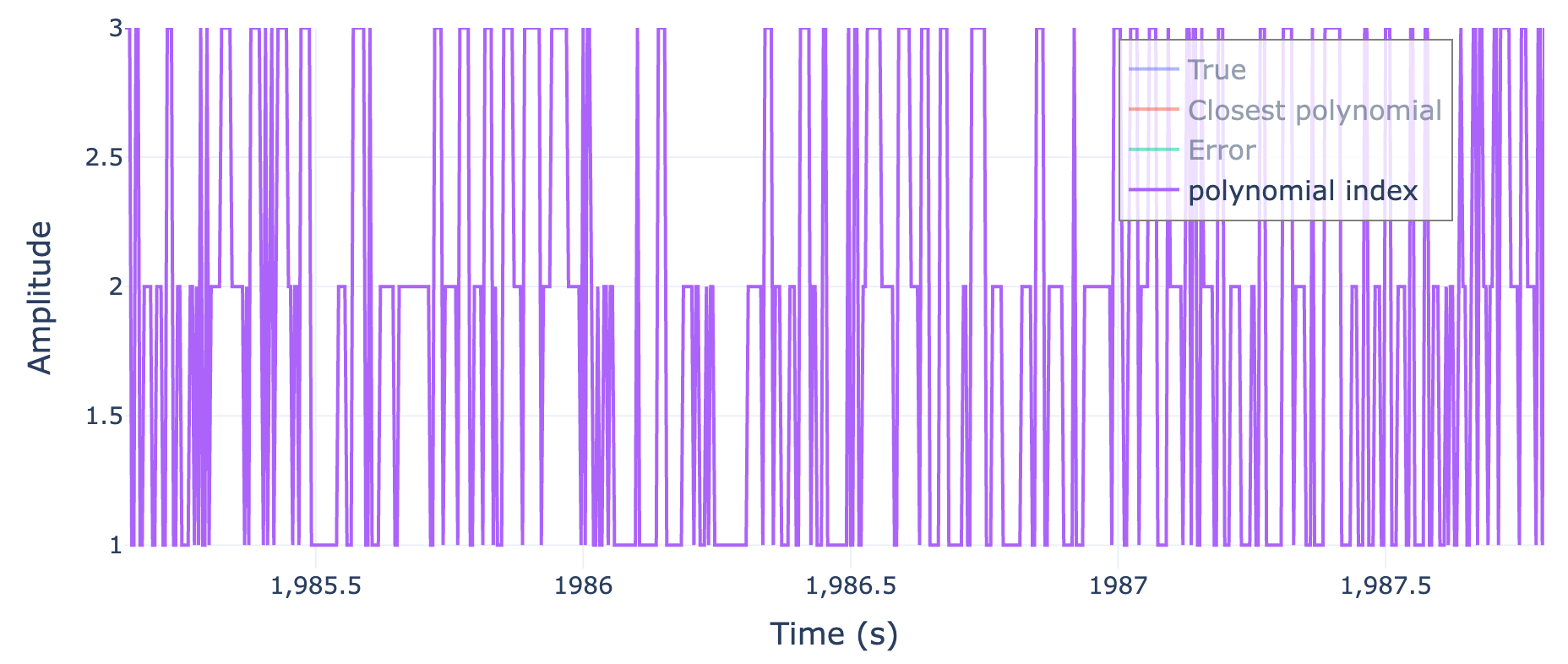}  
\end{center}
\caption{Zoom on a time interval of the fitting experiment invoked in Figure \ref{fig:fit-example} showing the evolution of the index $j\in \{1,2,3\}$ of the polynomial $P_j$ providing the closest prediction $P_j(x)$ to $y$. }\label{fig:polindex}
\end{figure} 
\item[Setting the alarm thresholds] \e 
Using the model $F_p^{(s)}$ associated to each sensor, the sequence of raw errors defined by \eqref{defdeek} is computed along the training file. Then a rolling window average is computed in order to get the sequence of residuals as defined by \eqref{defder}. The alarm threshold on the residual is then defined by:
\begin{equation}
\texttt{th}^{(s)}:= 1.2 \times \max_k \left[r_k^{(s)}\vert_\text{train file}\right] \label{defdeth}
\end{equation}
Recall that this threshold is defined for each pair $(p,s)$ of a patient $p$ and  a sensor $s$ that is available for that specific patient. \\ 
\item[Selecting the eligible sensors for patient $p$] \e 
The concept of eligible sensors has been already introduced in Section \ref{sec:defetnot}. In particular, the threshold used in Figure \ref{fig:eligibility} in order to decide which sensor is eligible is precisely the same as the one defined at the end of the previous section [see \eqref{defdeth}]. More precisely, the eligible sensors are those for which the computation of the residual (from averaging the raw error of $F^{(s)}(x,y)$) on the remaining working seizure-free files (see the first step of the process) leads to a False Alarm rate that is lower than 0.01\%. \textbf{For each patient, only the eligible sensors (different for each patient) are used in the remainder of the evaluation process}. 
\e The implicit assumption behind this choice is that the sensors do not show the same degree of \textit{characterizability}. Hence only those for which the interictal normality is \textit{robustly characterizable} should be used in the construction of early-warning-of-seizure system. 
\e It is also important to underline that this step is the last step where the false alarm induced by a residual of a sensor is evaluated. All eligible sensors are considered, by selection, to induce very low false alarm rates by the very definition of sensors eligibility. 
\e This is justified by the fact that, as it is discussed in the previous sections, the very definition of false alarm on files involving seizure onsets is not available on solid basis as the early detection might occur more than one hour before the seizure onset. This makes too hazardous and highly irrelevant to consider false alarm on these files. On the contrary, the ratios between the duration of the validation seizure-free files and that of the training data assesses that this measure of false alarm is quite relevant. \\ 
\item[Evaluating the early warning over files containing seizure onsets] \e 
For each of the eligible sensors of patient $p$, the model is used to generate the residual over all the patient's files containing seizure onsets, namely the set of files denoted earlier by $\mathcal F_p^S$. Recall that the residual are computed by first generating the raw error, then by use $20$-seconds rolling averaging windows that provide averaged version of the error which represents the residual that is sampled each 10 sec. Those windows\footnote{Notice that this means that the evaluation used in this paper is segment-based and not event-based using the terminology used in the state-of-the-art discussion of Section \ref{sec:state-metrics}.} (segments) are then declared to be \textit{alarming} if their associated average is greater than the threshold $\texttt{th}^{(s)}$ defined by \eqref{defdeth} for this specific eligible sensor.\ \\
\begin{center}
\tikz{
\node[rounded corners, fill=MidnightBlue!5, inner sep=6mm](Y){
\begin{minipage}{0.8\textwidth}
\color{MidnightBlue} Early detection is spotted as soon as one of the sensor's residual triggers an alarm. The earliest alarm prior to a specific seizure defines the early detection (leading time) for this alarm. When no alarm is fired, before the seizure onset that is since the beginning of the single seizure file, by any of the sensors' related residuals, the seizure is declared to be not early detected. 
\end{minipage}
};
\node[above] at(Y.north){\textbf{\sc (Early warning) / (leading time) definitions}};
}
\end{center}
\ \\ 
The patient-specific detection results are shown in Table \ref{fig:detection_per_patient} where for each patient, the number of seizures (\texttt{ns}) present in the patient files is given as well as: the number of early detected seizure (\texttt{nDetected}) in the sense explained above, the leading time (in min) together with the list of sensors which triggered the earliest warning (for a seizure) which are shown in the column labelled \texttt{Used sensors}. The column \texttt{FA} recalls the worst false alarm rate among the eligible sensors during the eligibility assessing step. 
\e 
It is important to observe on Table \ref{fig:detection_per_patient} that all the patients are present\footnote{except patient \texttt{chb12} for which data has not been processed for technical reasons (files corrupted)} in the table. This means that for each patient there was at least one eligible sensor. 
\e Notice also that in addition to the residual generator associated to each individual sensor, the case where all the sensors are used, denoted by \texttt{All} in the table has been systematically tried for all the patients. This is done by defining the error to be the averaged absolute value of the raw errors for all sensors. This configuration showed useful only for patient $10$. 
\begin{remark}
\em 
The column showing the used sensors might contain useful information regarding the localization of the seizures for each patient. More rich information might be steered from this column provided that a much higher number of seizure is available per patient. This can be considered in future studies. 
\end{remark}
Table \ref{tab:earlywarningstats} provides statistics among all patients' seizures. The statistics are provided using percentiles over all the 129 seizures onsets contained in all the patients data. The percentiles are computed for the following three quantities:\\
\begin{itemize}
\item[$\checkmark$] The leading time (in min) which shows in particular that 50\% of the early detected seizures triggered warnings earlier than 26 min. $75\%$ of them correspond to warnings triggered at least 6 min earlier. The shortest leading time being 1.3 min. \\ 
\item[$\checkmark$] The severity of the alarm that is defined by the value of the residual. Recall that the latter should be greater than 1.2 as the residual is normalized by the maximum value of the residual on training datasets. This explains why the minimum severity is equal to the threshold set to 1.2 in \eqref{defdeth}. \\
\item[$\checkmark$] The Detection rate which is the number of early detected seizure to the total number of seizure present in the patient's data. This is computed by first computing the ratio per patient and then deriving the percentiles over the patients. This column shows that only 10\% of the patients got all their seizures early detected while 35\% of the patients witnessed a detection rate of 50\%. These numbers however are quite fragile because of the relatively low number of seizure for almost all the patients. They should also be evaluated based on a 0\% of false alarm which suggests that for 35\% of the patients, it is possible to trigger early warnings for half of the seizure' onsets and this with almost no false alarm.
\begin{remark}
\em 
Notice that no \textbf{global statistics over all patients of early warnings are provided}. This is because such statistics contradict the main message of this paper which has been stated earlier (see statement 2 on page \pageref{stat2}). This message stipulates that the early warning mechanism might be unsuccessful for some patients while it is persistently efficient for others. This last possibility is sufficient to make it an eligible solution provided that the preliminary test regarding the robustness of the normality characterization is undertaken and which, when successful, is followed by another test on several seizure onsets which examine whether, in the case of the specific patient, early normality characterization violations are present prior to seizures onsets. It is not because one of these conditions (stability and early signs) are not satisfied for many patients, that one should state that the solution is not operational. To state it more clearly, if the early detection rate is 100\% for one patient and 0\% for another, then there is no point in considering a global early detection rate of 50\% for this set of two patients. Rather one should state that it would be a perfect solution for the former while unfortunately, it does not apply to the later as it is the case for many health-related solutions. \\
\end{remark}
\end{itemize}
\end{description}
Finally, Figure \ref{fig:curveschb03}, \ref{fig:curveschb10}, \ref{fig:curveschb11}, \ref{fig:curveschb17} and \ref{fig:curveschb19} show different examples of residuals behaviour on interictal seizure-free files and on files containing seizure. This enables to examine concrete instances of early warning periods preceding the seizures onset. Hopefully, the examination of these Figures convinces the reader that such difference of behaviour cannot be the expression of chance. 
\clearpage
\begin{table}[]
\footnotesize
    \centering
    \caption{\noindent Patient-specific statistics of the number of polynomials $n_p$ [see \eqref{defdeFimplicit}] and the total number of coefficients over sensors' piece-wise polynomial models also denoted as model's cardinality [see \eqref{defdecard}].}
    \input{images/df_stat_card}
    \label{tab:df_stat_card}
\end{table}

\clearpage
\begin{landscape}
    \begin{table}[p]    
    \caption{\noindent Early warning results for all the patients under 0 False alarm rate eligibility condition. The columns show the earliest early warning for anticipated seizures, the total number of seizure (\texttt{ns}), the number of early anticipated seizure (\texttt{nDetected}) and the minimal list of sensors that successfully anticipated the seizure on a maximum leading time basis.}
    \label{fig:detection_per_patient}
   \begin{center}
   \footnotesize
    \input{df_detection.tex}
    \end{center} 
\end{table}

\end{landscape}
\clearpage

\begin{table}
\footnotesize
    \centering
    \caption{\noindent Statistics of early warning (leading times, severity and detection rates)  among all patients. For instance, $50\%$ of patients see more than 57\% of their seizures early while 50\% of all seizures are early anticipated with more than 26.8 minutes. All results are obtained by using for each patients only those sensors that showed 0\% false alarm on seizure-free files in a train/test split on a file basis (see Figure \ref{fig:train_stats}).}
    \input{df_percentiles}
    \label{tab:earlywarningstats}
\end{table}

\section{Conclusion and future investigation}\label{sec:conc}
In this paper, a new class of residual generation algorithm is proposed for early warning of epileptic seizures. The algorithm fits as many residual generators as there are EEG channels on a patient-specific basis as the normality is not defined via a collective synchronization-related characteristics. The fitting is based on a one class framework in which no seizure is needed in the training data. Only the interictal time series are used in order to characterize the normality (far from the seizures). As the fitting is based on the parsimonious identification of implicit piece-wise polynomial (affine in this paper) relationships, the extrapolation power of the model is enhanced and the false alarm is low. Despite of this inherent property, a rigorous process for selecting the sensors that are eligible for use in alarm firing is defined. Those sensors that might differ among patients show robust characterization of interictal normality among the train and the validation seizure-free datasets. 
\e The whole methodology is validated using the first 20 patients of the widely used \texttt{CHB-MIT} database. The early detection results show promising leading times (median of 26 min) with 100\% of early detection for 10\% of the patients and of more than 57\% for 50\% of the patients, and this for less than 0.01\% of false alarm rate on a 10 sec segment length basis. Nevertheless, as only patient-specific statistics are justifiably considered, given the relatively small number of seizures per patients, the relevance of the above cited statistics remain fragile
\e The quality of the results show a dispersion over the set of patients in terms of successful early detection rate and in terms of the successful set of sensors. This justifies the patient-specific and sensor-specific residual generators design adopted in this contribution. 
\e Future works include the application of of the methodology on different datasets in order to evaluate its genericity on the one hand and the exploration of different settings of the hyper parameters that have been set arbitrarily set in the current contribution. This includes the averaging window, the security margin used to define the threshold (20\% of the maximum value over the training data), the false alarm rate used in the definition of the eligibility as well as the decision period (taken to be 10 sec in the current contribution).  
\e 
{\bf Acknowledgment} The author gratefully acknowledges the fruitful discussions with Ashley Galanti from \texttt{AMG-Detection} regarding this fascinating issue during her visit to the \texttt{Gipsa-lab} and the University of Grenoble Alpes in September 2026. 
\bibliographystyle{siamplain}
\bibliography{references}

\end{document}

%% file: images/df_stat_card.tex
\renewcommand{\arraystretch}{1.25}
\rowcolors{2}{white}{stripe}
\begin{tabular}{|lcc|}
\rowcolor{head}
\color{white}\bfseries Patient & \color{white}\bfseries \# polynomials ($n_p$) & \color{white}\bfseries Cardinality ($\texttt{card}[F]$) \\
\midrule
\textbf{chb01} & 2.52 ± 0.5 & 13.76 ± 2.8 \\
\textbf{chb02} & 3.43 ± 1.0 & 17.71 ± 4.9 \\
\textbf{chb03} & 3.43 ± 0.66 & 17.67 ± 3.4 \\
\textbf{chb04} & 3.05 ± 0.79 & 15.71 ± 4.1 \\
\textbf{chb05} & 3.57 ± 1.0 & 18.76 ± 4.7 \\
\textbf{chb06} & 5.00 ± 1.4 & 26.19 ± 6.8 \\
\textbf{chb07} & 2.86 ± 0.56 & 15.43 ± 2.9 \\
\textbf{chb08} & 5.00 ± 0.62 & 25.71 ± 3.3 \\
\textbf{chb09} & 3.19 ± 0.5 & 17.00 ± 2.5 \\
\textbf{chb10} & 4.29 ± 1.1 & 22.24 ± 5.4 \\
\textbf{chb11} & 3.19 ± 0.59 & 17.00 ± 2.9 \\
\textbf{chb13} & 3.33 ± 0.84 & 17.67 ± 4.3 \\
\textbf{chb14} & 5.29 ± 0.63 & 28.19 ± 2.7 \\
\textbf{chb15} & 2.81 ± 0.56 & 14.62 ± 3.0 \\
\textbf{chb16} & 3.14 ± 0.64 & 16.38 ± 3.4 \\
\textbf{chb17} & 3.95 ± 0.49 & 20.24 ± 2.9 \\
\textbf{chb18} & 3.72 ± 0.45 & 19.72 ± 2.7 \\
\textbf{chb19} & 3.19 ± 0.73 & 16.71 ± 3.8 \\
\textbf{chb20} & 3.24 ± 0.61 & 17.29 ± 3.4 \\
\textbf{chb21} & 3.57 ± 0.66 & 18.86 ± 3.0 \\
max & 8 & 40 \\
\bottomrule
\bottomrule
\end{tabular}

%% file: df_detection.tex
\renewcommand{\arraystretch}{1.25}
\rowcolors{2}{white}{stripe}
\begin{tabular}{|llllll|}
\rowcolor{head}
\color{white}\bfseries Patient &\color{white}\bfseries FA &\color{white}\bfseries Leading  time (min) & \color{white}\bfseries ns & \color{white}\bfseries nDetected & \color{white}\bfseries Used sensors (max leading time) \\
\midrule
\textbf{chb01} & 0.0\% & [25.17, 27.83, 37.83, 4.5] & 7 & 4 & [ P3-O1,FP2-F8 ] \\
\textbf{chb02} & 0.0\% & [53.83] & 2 & 1 & [ CZ-PZ ] \\
\textbf{chb03} & 0.0\% & [28.33, 42.83, 32.67, 4.83] & 7 & 4 & [ FZ-CZ ] \\
\textbf{chb04} & 0.0\% & [127.5, 10.5] & 4 & 2 & [ T7-P7,P3-O1,FP2-F4 ] \\
\textbf{chb05} & 0.0\% & [29.83, 4.67, 4.17] & 5 & 3 & [ P8-O2 ] \\
\textbf{chb06} & 0.0\% & [71.0, 33.67] & 9 & 2 & [ CZ-PZ,FP2-F4 ] \\
\textbf{chb07} & 0.0\% & [2.67, 48.33] & 2 & 2 & [ P8-O2,P7-O1 ] \\
\textbf{chb08} & 0.0\% & [49.33, 30.17, 39.83, 44.17, 34.33] & 5 & 5 & [ T7-P7,P3-O1,F4-C4 ] \\
\textbf{chb09} & 0.0\% & [37.67, 46.67, 203.5] & 4 & 3 & [ C4-P4,FP2-F8 ] \\
\textbf{chb10} & 0.0\% & [38.5, 14.0, 112.0] & 7 & 3 & [ All,C3-P3 ] \\
\textbf{chb11} & 0.0\% & [6.5, 5.67] & 3 & 2 & [ T7-P7 ] \\
\textbf{chb13} & 0.0\% & [8.0, 11.67] & 12 & 2 & [ FZ-CZ ] \\
\textbf{chb14} & 0.0\% & [28.67, 50.0, 28.67, 1.33, 44.83, 7.5] & 8 & 6 & [ P8-O2,P4-O2,FP2-F4,C4-P4,FP2-F8 ] \\
\textbf{chb15} & 0.0\% & [36.33] & 20 & 1 & [ F4-C4 ] \\
\textbf{chb16} & 0.0\% & [2.67, 8.83, 4.17, 16.33, 12.5] & 10 & 5 & [ CZ-PZ,C3-P3 ] \\
\textbf{chb17} & 0.0\% & [25.83, 24.0, 13.17] & 3 & 3 & [ T7-P7,P7-O1,FP2-F8 ] \\
\textbf{chb18} & 0.0\% & [3.67, 36.17, 3.0, 2.5] & 6 & 4 & [ P8-O2,CZ-PZ,FP2-F4 ] \\
\textbf{chb19} & 0.0\% & [4.67, 31.17] & 3 & 2 & [ FZ-CZ ] \\
\textbf{chb20} & 0.0\% & [22.33] & 8 & 1 & [ CZ-PZ ] \\
\textbf{chb21} & 0.0\% & [1.33] & 4 & 1 & [ FZ-CZ ] \\
\bottomrule
\end{tabular}

%% file: df_percentiles.tex
\renewcommand{\arraystretch}{1.25}
\rowcolors{2}{white}{stripe}
\begin{tabular}{|lrrr|}
\rowcolor{head}
\color{white}\bfseries Quantile & \color{white}\bfseries Lead time (min) & \color{white}\bfseries severity & \color{white}\bfseries Detection rate (\%) \\
\midrule
0\% & 1.33 & 1.20 & 5 \\
5\% & 2.63 & 1.21 & 12 \\
10\% & 3.34 & 1.23 & 16 \\
25\% & 6.29 & 1.29 & 38 \\
35\% & 11.88 & 1.36 & 50 \\
50\% & 26.83 & 1.48 & 57 \\
75\% & 38.00 & 2.91 & 68 \\
90\% & 49.66 & 4.37 & 100 \\
95\% & 81.25 & 5.03 & 100 \\
97\% & 117.43 & 5.88 & 100 \\
98\% & 125.95 & 6.88 & 100 \\
99\% & 161.70 & 7.97 & 100 \\
100\% & 203.50 & 9.08 & 100 \\
\bottomrule
\end{tabular}